\documentclass{jaa}
\usepackage{natbib}
\usepackage{natbib}
\usepackage{graphicx}
\usepackage{epstopdf}
\usepackage{pdfpages}

\usepackage{psfrag}

\usepackage{xurl} 
\usepackage{hyperref} 

\hypersetup{
    colorlinks=true,
    linkcolor=blue,   
    urlcolor=blue,   
    citecolor=blue   
}

\begin{document}\sloppy

\title{Real-time Identification of Space Weather Important Events}


\author{P K Manoharan\textsuperscript{1,2,*} }
\affilOne{\textsuperscript{1}Heliophysics Science Division, NASA Goddard Space Flight Center, Greenbelt, MD 20771, USA \\}
\affilTwo{\textsuperscript{2}The Catholic University of America, Washington, DC 20064, USA}


\twocolumn[{

\maketitle

\corres{periasamy.k.manoharan@nasa.gov, mano.rac@gmail.com}

\msinfo{21 September 2026}{21 September 2026}

\begin{abstract}

\newpage

A key challenge in heliophysics is accurately predicting the timing and location of powerful 
solar eruptions that propagate high-impact space weather disturbances throughout the heliosphere. 
This paper reviews methods for locating magnetic non-potentiality signatures within active 
regions---specifically at the low-coronal heights where eruptions originate---to enhance 
predictive capabilities for intense eruptive events. We present the magnetic characteristics 
linked to the eruptive behaviors of several complex active regions, including the super-active 
regions of October--November 2003 and May 2024. Continuous measurements of unsigned magnetic 
flux from the Michelson Doppler Imager (MDI) onboard SOHO and the Helioseismic and Magnetic 
Imager (HMI) aboard SDO provided critical datasets for identifying the onset signatures of 
impactful solar eruptions. Additionally, radio probing at 5--10~GHz from the USAF Radio Solar 
Telescope Network (RSTN) enabled the inference of thermal conditions within the active region
atmosphere. 
We highlight that a routine co-observing framework is particularly effective for identifying 
intense eruption sites as they approach the solar central meridian. Our results demonstrate 
that a highly non-potential magnetic field within the active region atmosphere, combined with 
severely elevated plasma temperatures, forms the necessary condition for producing the most 
powerful eruptions, including high-speed coronal mass ejections (CMEs) and intense solar 
energetic particle (SEP) events.

\end{abstract}


}]

\setcitestyle{authoryear,round} 

\doinum{12.3456/s78910-011-012-3}
\artcitid{\#\#\#\#}
\volnum{000}
\year{0000}
\pgrange{1--}
\setcounter{page}{1}
\lp{1}

\section{Introduction -- Space Weather Impact Events}
\label{sec:section_1}

The solar magnetic field is the primary driver of the diverse phenomena that define solar 
activity. It controls a wide spectrum of solar phenomena, spanning gradually evolving 
features---such as sunspots, coronal holes, and coronal loops---to highly explosive events, 
including the acceleration of the solar wind and coronal mass ejections (CMEs). Within the 
solar atmosphere, the continual reconfiguration of the magnetic field topology dictates 
plasma structures, regulates the storage of free magnetic energy, and governs its sudden 
release during eruptive events \citep[e.g.,][]{priest2002, mano2003, Aschwanden2019, 
priest2023, karpen2024}.

Active regions develop at the sites of strong, concentrated surface magnetic flux, presenting 
in simple scenarios as bipolar sunspot groups. Through magnetic reconnection driven by sheared 
flows and magnetohydrodynamic (MHD) turbulence, magnetic energy is converted into plasma 
kinetic energy, which subsequently heats the plasma and accelerates particles in solar flares. 
Notably, active regions associated with complex configurations, specifically those categorized 
as $\gamma$ or $\gamma$-$\delta$ under the Mount Wilson classification 
\citep[e.g.,][]{hale1919, kunzel1965}, possess the non-potentiality and high magnetic shear 
necessary to trigger energetic flares, CMEs, and intense particle events. However, such 
potentially eruptive complex regions constitute less than 1{\%} of all sunspots; the population 
is otherwise dominated by simpler, less active bipolar $\beta$ configurations 
\citep[e.g.,][]{jaeggli2016}.

\begin{figure}[h]
	\centering
        \includegraphics[width=7.8cm]{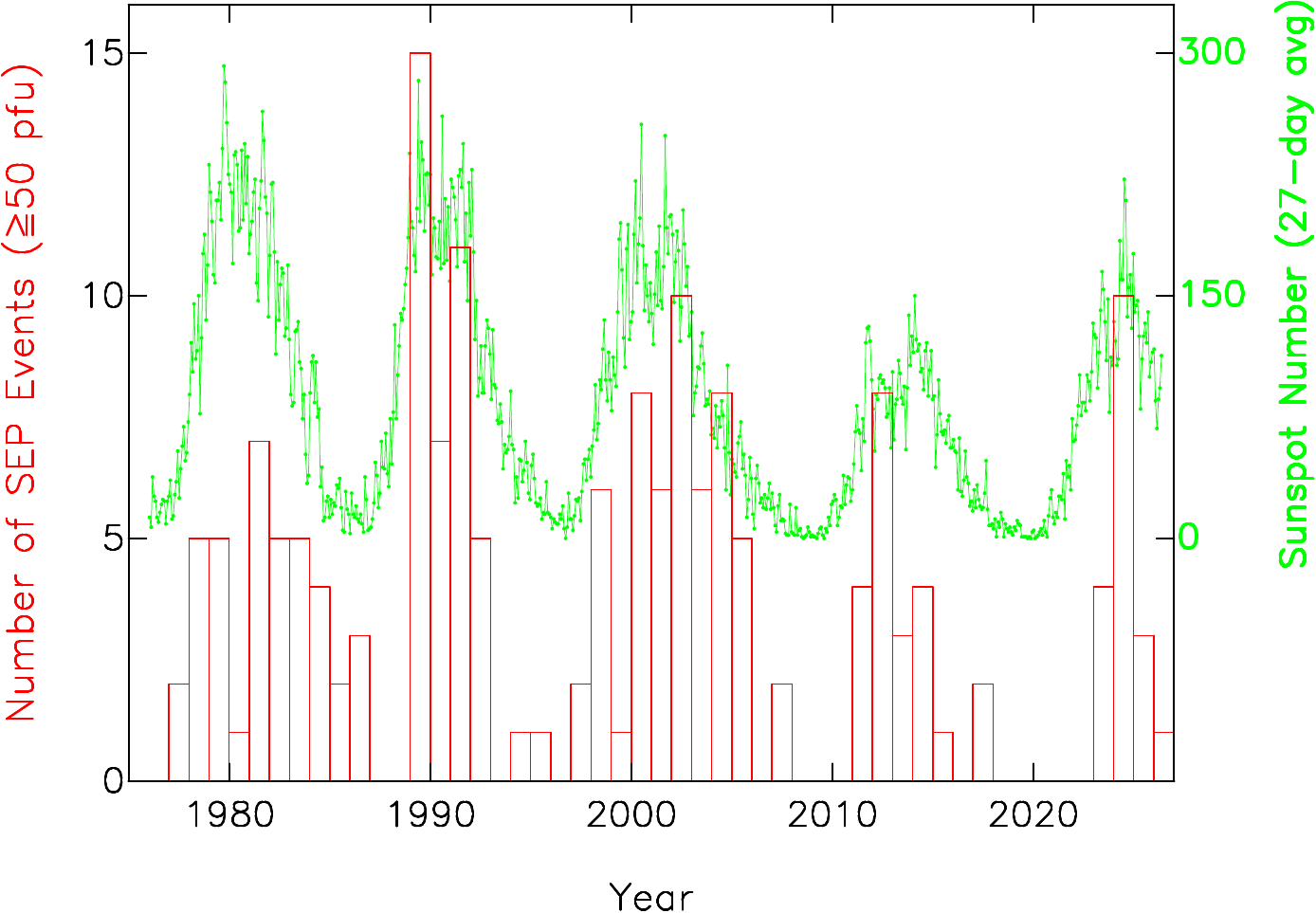}
\caption{
	Plot of sunspot numbers, averaged over a 27-day period (green). Histogram 
	of SEP events observed between January 1976 and January 2026 (red). It 
	includes 173 fairly intense events of peak proton flux, $\ge$50 pfu, at 
	energies $>$10~MeV (1~pfu~=~1~cm$^{-2}$sr$^{-1}$s$^{-1}$).  
	}
  \label{fig_1}
\end{figure}

From the perspective of space weather forecasting, inferring the plasma conditions and 
magnetic field strength associated with this small subset of potentially eruptive, complex, 
and current-heavy active regions is critical. The large, fast CMEs driven by these regions 
generate widespread disturbances throughout the heliosphere by propagating shocks and 
accelerating electrons and ions, as evidenced by solar energetic particle (SEP) events 
extending well beyond the orbit of Mars. Intense SEP events pose severe radiation hazards 
to astronauts, space-based infrastructure, and high-altitude commercial flights
\citep{lanzerotti2001, jones2005, townsend2003}; the 
largest of these events can even cause total satellite failure \citep[e.g.,][]{eastwood2017}. 

Simultaneously, intense ionospheric disturbances induced by the associated large flares cause 
severe disruptions to high-frequency radio communications and global navigation satellite 
systems (GNSS) \citep[e.g.,][]{coster2026}.
Furthermore, fast CMEs propagating along the Sun--Earth line can result in severe 
geomagnetic storms that drive geomagnetically induced currents (GICs), threatening 
ground-based technological systems such as power grids and long-distance pipelines. 
\citep[e.g.,][]{vania2020}.  The massive 
influx of energetic particles guided along Earth's magnetic field lines toward the poles 
can also cause brilliant, low-latitude auroral displays \citep[e.g.,][]{kataoka2021}.
Ultimately, these powerful flares, energetic CMEs, and extreme SEP events are all driven by 
the sudden release of vast amounts of stored magnetic energy via magnetic reconnection 
occurring above highly complex active regions. As illustrated by the multi-cycle overview 
in Figure \ref{fig_1}, the occurrence rate of these transient phenomena 
(CME-associated SEPs) is strictly modulated by the 11-year solar 
cycle.\footnote{\url{www.ngdc.noaa.gov/stp/space-weather/solar-data/}}
During solar minimum, active regions are magnetically simple, 
resulting in minimal energy storage and a near-absence of high-intensity SEP events (refer 
to bottom figure). Conversely, as the cycle advances toward solar maximum, more complex 
and highly sheared magnetic configurations emerge. This leads to a synchronized spike in 
sunspot numbers, major eruptive events, and their associated heliospheric phenomena.

\section{Action Region Field Strength at Eruption Height} 
\label{sec:section_2}

Accurately forecasting the timing and spatial origin of major solar
eruptions from each developing active region remains highly challenging.
This difficulty arises because precise forecasting demands mapping
both the magnetic field's evolution and the local plasma conditions
from the chromosphere through the low corona---the region where these
eruptions originate. While ground-based solar telescopes and
space-borne instruments systematically measure the solar magnetic
field at the photospheric level, the field undergoes substantial
evolution and structural reconfiguration between the photosphere and
the corona \citep[e.g.,][]{STWU2006, inoue2018}. Consequently,
tracking coronal plasma conditions and magnetic fields is essential to
quantify the free magnetic energy stored and subsequently released
during solar flares, prominence eruptions, CMEs, and particle acceleration events. 

Although X-ray and extreme
ultraviolet (EUV) observations successfully trace the morphological
evolution of an active region—revealing emissions from the hot, dense,
and inhomogeneous plasma trapped within complex magnetic loops—they
provide structural configurations rather than direct, quantitative
measurements of coronal magnetic field strength
\citep[e.g.,][]{metcalf1994}. Therefore, many solar eruption studies
rely heavily on numerical modeling to extrapolate observed
photospheric vector fields upward to reconstruct the three-dimensional
coronal magnetic structure. However, these models are inherently
limited by simplistic assumptions of potentiality or idealized
force-free conditions, which often struggle to fully capture complex,
non-potential currents near the lower boundary
\citep[e.g.,][]{lee1998, mackay2006, wiegelmann2017}.

\subsection{Photospheric Magnetograms}

A photospheric magnetogram provides a two-dimensional map of the magnetic field strength 
and polarity on the Sun's surface. 
For example, the Michelson Doppler Imager (MDI) onboard the Solar and Heliospheric 
Observatory (SOHO) routinely provides line-of-sight (longitudinal) magnetic field 
measurements in the photosphere \citep{scherrer1995}.
Moving beyond longitudinal data, vector magnetographs 
measure the field components perpendicular to the line of sight (transverse components), 
from which three components of the magnetic field vector can be derived. Prominent 
instruments capable of these vector measurements include the ground-based National Solar 
Observatory's Synoptic Optical Long-term Investigations of the Sun (SOLIS) instrument 
\citep{keller1998} and the Helioseismic and Magnetic Imager (HMI) aboard the Solar 
Dynamics Observatory (SDO) satellite \citep{scherrer2012}.

At the photospheric level, the magnetic field strengths of typical active regions 
commonly reach up to a few thousand Gauss, whereas highly complex configurations can 
exhibit exceedingly large field strengths approaching 4000--6000~G 
\citep[e.g.,][]{livingston2006}. The upward extension of these photospheric fields, 
coupled with the flow of electric currents into higher atmospheric layers, governs 
the formation of the coronal magnetic architecture. Along any given line of sight, 
this magnetic field strength systematically decreases with increasing height above the 
photosphere.

\subsection{Solar Cycle Variation of Radio Flux Density}

Solar radio emissions are produced by diverse plasma mechanisms, including
free-free emission (bremsstrahlung), plasma emission, gyroresonance, and
gyrosynchrotron radiation. Together, these processes offer a powerful
diagnostic probe of the extended solar atmosphere. Within the coronal layers,
free electrons gyrate around magnetic field lines, making thermal gyroresonance
the dominant emission mechanism responsible for the compact, intensely bright
microwave signatures observed over active regions. This microwave gyroresonance
emission has been studied extensively, with comprehensive overviews provided in
several classical papers and review articles \citep[e.g.,][]{zheleznyakov1962,
kakinuma1962, kundu1977, bastian1998, pick2003, pick2008, costas2021}.

At radio wavelengths, the atmospheric opacity is dominated by free-free
interactions and decreases sharply with increasing observing frequency.
Because the absorption coefficient drops at higher frequencies
($\approx$1--10~GHz), shorter wavelengths can escape from much deeper, high-density
layers of the solar atmosphere. Selecting observation wavelengths across the
centimeter-to-decimeter range thus enables depth-dependent radial probing
from the upper corona down to the chromosphere.
The resulting multi-frequency signatures of thermal bremsstrahlung and gyromagnetic
emissions uniquely provide direct, quantitative diagnostics of both the magnetic
field strength and the plasma temperature within these distinct atmospheric layers.
This thermal gyroemission depends intrinsically on the local coronal density,
temperature, and magnetic field strength
\citep[e.g.,][]{zlotnik1968, holman1985, jeff2006, white2004}.

\begin{figure}[t]
	\centering
        \includegraphics[width=8.3cm]{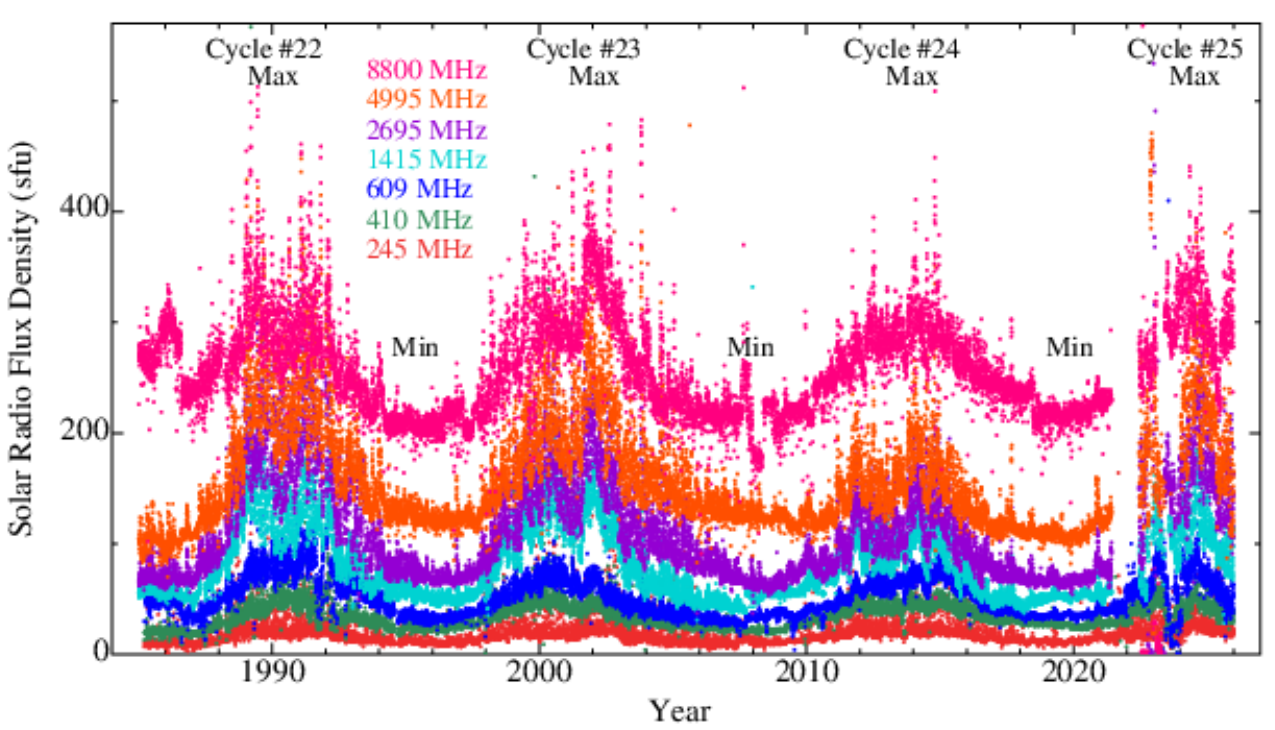}
\caption{
	Daily solar radio flux observations across seven discrete frequencies (245 to 8800 MHz) 
	from the RSTN Sagamore Hill Observatory spanning about four solar cycles, covering
	between 1985 and 2025. The downward vertical layout maps the transition from 
	high-frequency chromospheric emissions to low-frequency coronal emissions. The 
	cyclic variation tracks the 11-year solar activity cycle, superimposed with sharp 
	non-thermal bursts.
	}
  \label{fig_2}
\end{figure}

Figure~\ref{fig_2} shows the multi-solar-cycle view of daily radio observations at seven frequencies
between 245 and 8800~MHz, obtained from the Sagamore Hill Observatory of the USAF Radio Solar Telescope 
Network (RSTN).\footnote{The RSTN is a global network operated by the US Air Force, comprising four 
observatories located at Sagamore Hill, Palehua, San Vito, and Learmonth. The observational data, 
spanning eight discrete frequencies between 245~MHz and 15.4~GHz, are maintained by NOAA's National 
Centers for Environmental Information (NCEI) and the Space Weather Prediction Center (SWPC) at 
\url{www.ncei.noaa.gov/products/space-weather}.} As discussed, the effective radio emission height 
decreases from the corona down to the chromosphere as the observing frequency increases from 245~MHz 
to 8800~MHz. At low frequencies ($<$1~GHz), the baseline flux is frequently dominated by sporadic, 
non-thermal bursty emissions, such as Type~I through Type~V radio bursts \citep[e.g.,][]{melrose1980}. 
During solar cycle minima, the baseline flux drops to its minimum thermal level. As solar activity rises, 
the radio flux increases in close synchronization with the sunspot cycle, peaking at solar maximum due 
to the combined contributions of intense thermal microwave components and non-thermal transient bursts.

\subsection{Isolating the Slowly Varying Component}

For this study, we specifically utilize solar radio measurements at frequencies $> 1$~GHz. 
In the datasets presented in subsequent sections, flare-associated transient spikes have 
been filtered out, ensuring that the reported flux density represents only the underlying 
background solar emission.

The slowly varying component (S-component), or background emission, originates primarily 
in active regions and is driven by thermal bremsstrahlung and low-harmonic gyroresonance 
radiation. It evolves gradually over timescales of days due to active region evolution 
and solar rotation. At a given frequency, the S-component forms the lower envelope of 
the observed radio flux. 
Superimposed on this background curve are rapid transient spikes caused by solar flares,
which exhibit quick rise and decay phases on timescales of minutes. A moving time-window 
filter (typically $\sim 30$--$60$~minutes) applied to the RSTN high-cadence 
($\sim 1\text{--s}$) raw data stream from each station effectively removes these 
short-duration non-thermal spikes. However, during periods of intense solar activity, 
overlapping flares can bias moving-window algorithms and artificially elevate the derived 
background curve. In such cases, continuous daily monitoring from geographically 
distributed observatories helps record the solar flux during flare-free intervals, thereby 
minimizing flare contamination. Furthermore, the longitudinal separation of these 
observatories is critical for mitigating localized radio frequency interference (RFI) 
from distinct non-solar sources.

In addition, spectral index analysis offers a diagnostic tool for isolating the S-component. 
The spectral index $\alpha$ characterizes the frequency dependence of the radio flux density 
$S(\nu)$, defined by $S(\nu) \propto \nu^\alpha$. Because the S-component is fundamentally 
thermal, it displays a stable, flat-to-positive spectral index ($\alpha \ge 0$) in the 
optically thin regime at centimeter wavelengths \citep[e.g.,][]{bastian2025}. Conversely, 
non-thermal flare emissions are dominated by gyrosynchrotron radiation from energetic 
electrons, exhibiting a steep, negative power-law index at frequencies above the spectral 
peak ($\sim 5$~GHz) \citep[e.g.,][]{wiehl1985}. These distinct physical characteristics 
allow clear identification of the quiet-Sun and active-region thermal structure without 
contamination from impulsive non-thermal flare enhancements. Consequently, continuous 
tracking of $\alpha$ serves as a reliable method to identify and isolate non-thermal 
contributions to the observed emission.

\subsection{Slowly Varying Emission and Magnetic Field Strength }

When a large active region is located on the disk, the slowly varying component 
(S-component) in excess above the quiet background emission is useful to identify and
track the gradual evolution of the active region. At microwave frequencies, 5-10 GHz, 
the slowly varying brightness distribution is related to the thermal gyroresonance 
\citep[e.g.,][]{alissandrakis1980} and represents the temperature and total amount of 
magnetic flux concentrated in the active regions on the face of the Sun. For example, 
the S-component flux density at 10.7~cm (2.8 GHz) correlates well with the sunspot 
number and it is used as a proxy index for measuring solar 
activity.\footnote{\url{https://swpc-drupal.woc.noaa.gov/}}

More specifically, the observation of the S-component of microwave emission can 
serve as a localized indicator of active region, directly revealing the 
electron/kinetic temperature of the upper solar atmosphere through simple 
observations. At low harmonics ($s$ = 1, 2, and 3), the gyroresonance emission 
originates from distinct layers where the local magnetic field strength ($B$) 
is directly related to the observing frequency ($\nu$), as given by:
\begin{equation} 
B = \frac{\nu}{2.8 \times s} \times 10^3 \text{~[G]},
\end{equation}
where $\nu$ is expressed in GHz 
\citep[e.g.,][]{kakinuma1962, zheleznyakov1962, zlotnik1968, holt1969}.
The effective temperature of gyroresonance emission is determined by the kinetic
temperature at the level of the harmonic layer. 

\begin{figure*}[t]
	\centering
	\includegraphics[width=15.3cm,angle=-0.0]{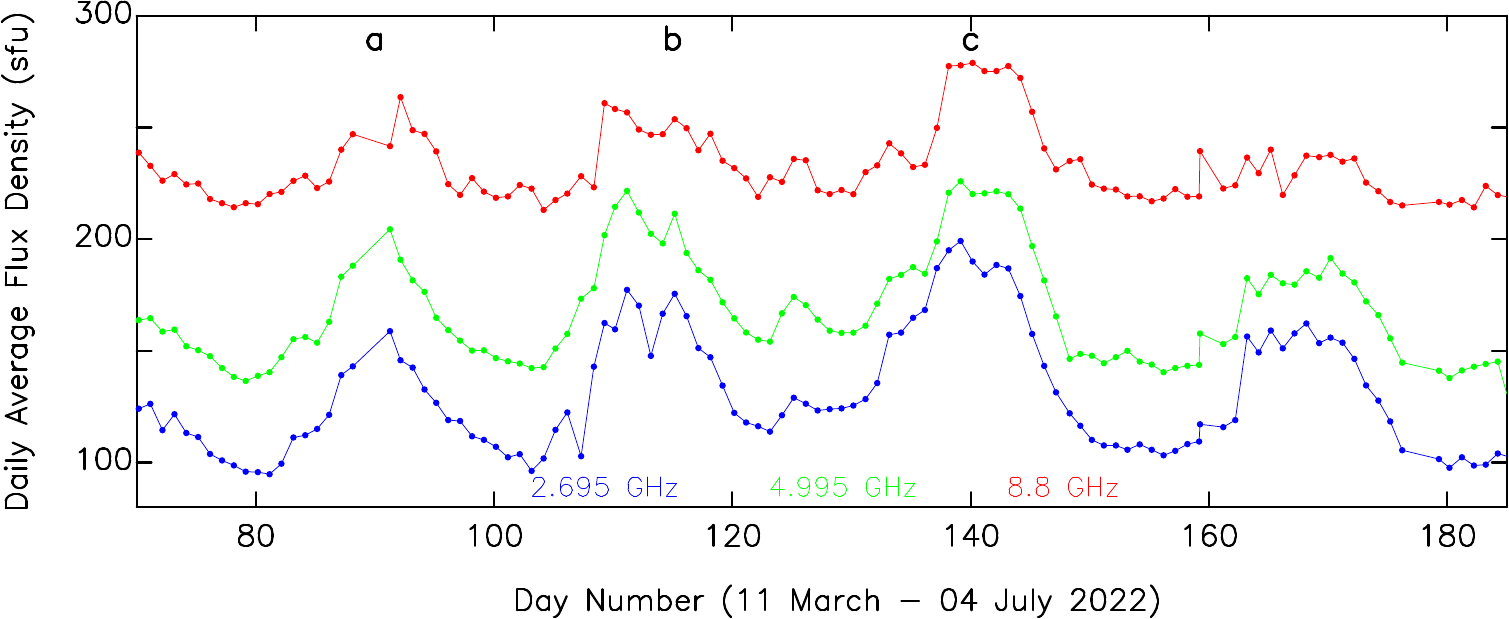} 
	\includegraphics[width=15.8cm]{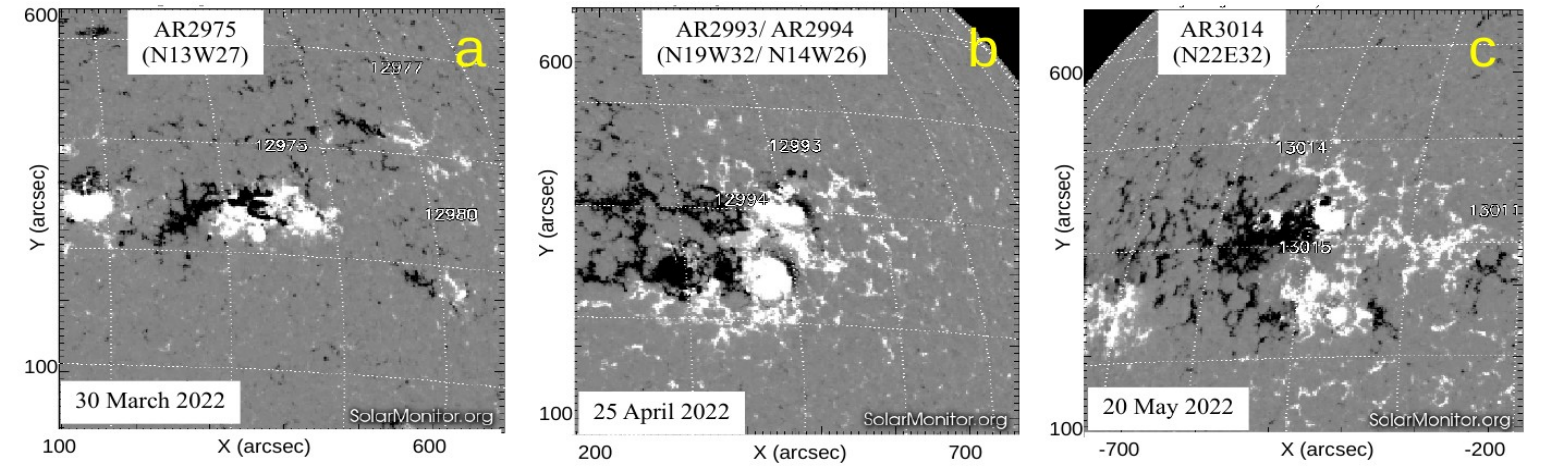}
	\caption{
		 (Top) Daily average background radio flux densities at 2.695, 4.995, and 8.8 GHz 
		 recorded 
		 by the RSTN Learmonth Observatory. (Bottom) HMI/SDO line-of-sight magnetograms on 
		 30 March, 25 April, and 30 May 2022, showing three distinct active region groups. 
		 Each of these active regions evolved into a `\(\beta \)-\(\gamma \)-\(\delta \)'
		 magnetic configuration, with their magnetic complexity peaking close to the time 
		 of maximum radio emission.
		 }
	\label{fig_3}
\end{figure*}

\begin{figure*}[t]
\centerline{
	\includegraphics[width=7.8cm,angle=-0.0]{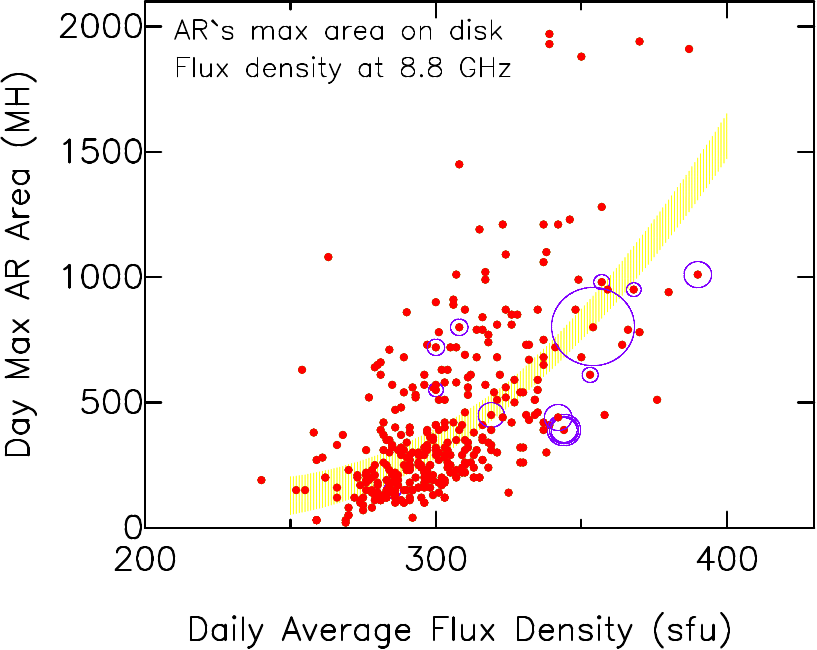}
\hspace*{0.03\textwidth}
	    \includegraphics[width=8.2cm,angle=-0.0]{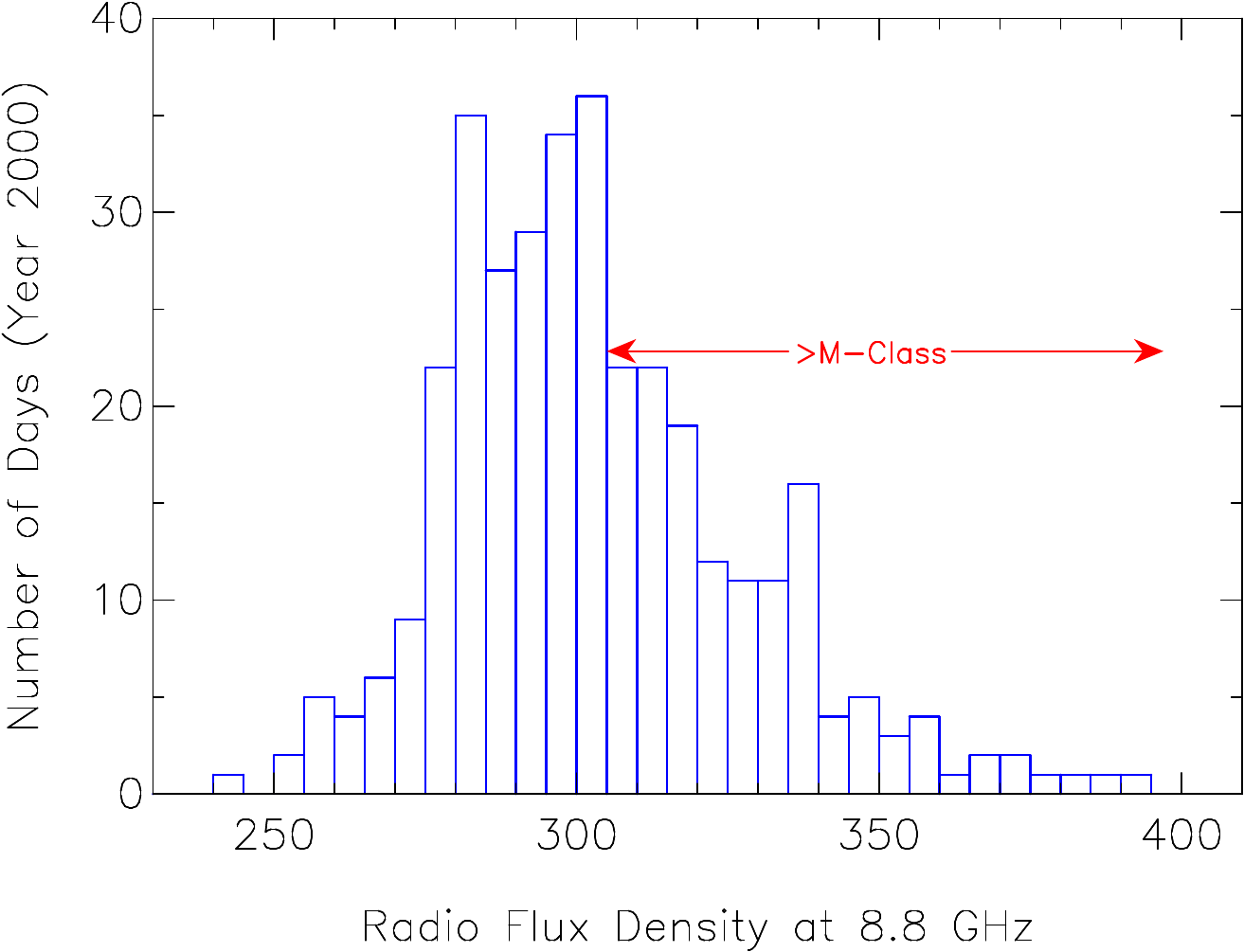}
           }
	\caption{
		(Left) Correlation between daily background radio flux density (in sfu) at 8.8 GHz 
		(obtained from the Sagamore-Hill observatory) and the maximum area of 
		the active region (in millionths of a hemisphere (MH)). The continuous 
		shaded patch indicates the best-fitted curve with a width of 
		$\pm~1-\sigma$ error of the data. The blue circles represent the X-class 
		flares in the specific active region; the smallest circle corresponds to 
		an X1 flare and the largest is the X5.7 flare, the Bastille Day event 
		occurred on July 14, 2000 at the complex AR~\#9077 
		($\beta$-$\delta$-$\gamma$). (Right) Histogram of the data plotted in 
		the left hand-side plot. It shows the number of days for each radio flux bin. 
		Most of the large flares ($\ge$M1-class) were observed when the radio 
		flux was $>$300 sfu (well above the background level).
	       }
\label{fig_4}
\end{figure*}

\subsection{Radio Tracking of Active Regions}

In a recent solar mapping study at 8.1--9.2~GHz utilizing the Arecibo 12-m radio 
telescope, \citet{mano2023solar} tracked the evolution of active regions as they 
rotated from the  east to the west limb of the Sun. 
This study demonstrated a strong correlation between microwave emission and the 
development of the underlying magnetic configuration, including the total area 
and number of sunspots within the active region. This approach helps determine 
both the field strength at the height corresponding to the observation frequency 
and the electron heating available above the background level.

At a frequency of $\sim$8.5 GHz, the magnetic field strength drops from 
$B_{8.5GHz}~\approx~1520$~to~$1010~G$, as the height increases between the harmonic 
layer $s$ = 2 to 3. The magnetic field is non-potential in active regions and it can 
increase before eruptive events. Particularly, the interest is the monitoring the state 
of active regions in real time.

In examining the relationship between the slowly varying component of microwave 
emission and the magnetic properties of the photospheric field measurements, the 
enhancement in radio flux density (as complex active regions cross the disk)
has been revealed as displayed in Figure \ref{fig_3}. The radio measurements 
plotted have been obtained from the RSTN Learmonth Observatory.
The top panel shows the daily average radio flux densities (at three frequencies, 
2.695, 4.995, and 8.8 GHz) plotted against day number.
The bottom panel shows the portions of magnetograms of three active regions on 
30 March, 25 April, and 30 May 2022. It is evident that during passage of the 
respective active region on the disk, the radio flux densities at all the 
frequencies increased above the background level (broad peaks are indicated by 
letters $a$, $b$, and $c$). Near the peak of the radio flux, these active
regions developed to `$\beta$-$\delta$-$\gamma$' configuration and intense
flares (M- and X-class flares) were observed. Although the configuration has
been similar, a large difference between peaks has been observed at each 
frequency.
Thus, a routine radio monitoring at frequencies corresponding to solar atmospheric 
layers between the chromosphere and the low corona, combined with photospheric 
field measurements, will allow to track the development of active regions. 

\subsection{Active Region Area and Radio Flux}

The radio flux also shows an increasing trend with the area of active regions. 
The statistical relation between the average radio flux density of the Sun at 8.8 GHz
(from RSTN Sagamore Observatory) and the maximum area of the active region (from NOAA
Space Weather Prediction Center) is shown in Figure \ref{fig_4}. This plot includes 
observations taken during the year 2000, which was close to the maximum of solar cycle
23. Although there is a correlation between the maximum area of the active region on 
the disk and the slowly varying component of the radio flux, the scatter is large. Most 
of the major X-class flares occurred when the radio flux level was well above the 
background.

\section{Characterizing Complex Active Regions}
\label{sec:section_3}

The most famous event associated with the complex active region is the Carrington 
Event of September 1859, with a peak $Dst$ index reaching an extraordinary value of 
about -1760 nT, the most powerful geomagnetic storm on record \citep{cliver2013, 
tsurutani2003}.  This was characterized by strong magnetic field concentrations 
and a particular compactness \citep{carrington1859}. Understanding the conditions 
and processes leading to such peculiar morphology and extreme events is essential 
for improving space weather prediction and mitigating its effects.

The radio diagnostic capabilities discussed in the previous section are primarily 
useful for investigating the magnetic field strength within the chromosphere-corona 
transition region. This critical interface is where solar eruptions originate 
\citep{white2007b}. To examine the activity of several highly active regions that 
produced impactful space weather eruptions, we employ centimetric X-band radio 
observations as a diagnostic tool, comparing daily radio measurements with 
photospheric magnetic fluxes obtained from the SDO/HMI and SOHO/MDI space 
missions. This analysis provides insights into the magnetic evolution that drives 
the onset of intense eruptions, the energetics of associated CMEs, and the 
acceleration characteristics of accompanying SEP events.

\begin{figure*}[t]
	\centering
        \includegraphics[width=8.6cm]{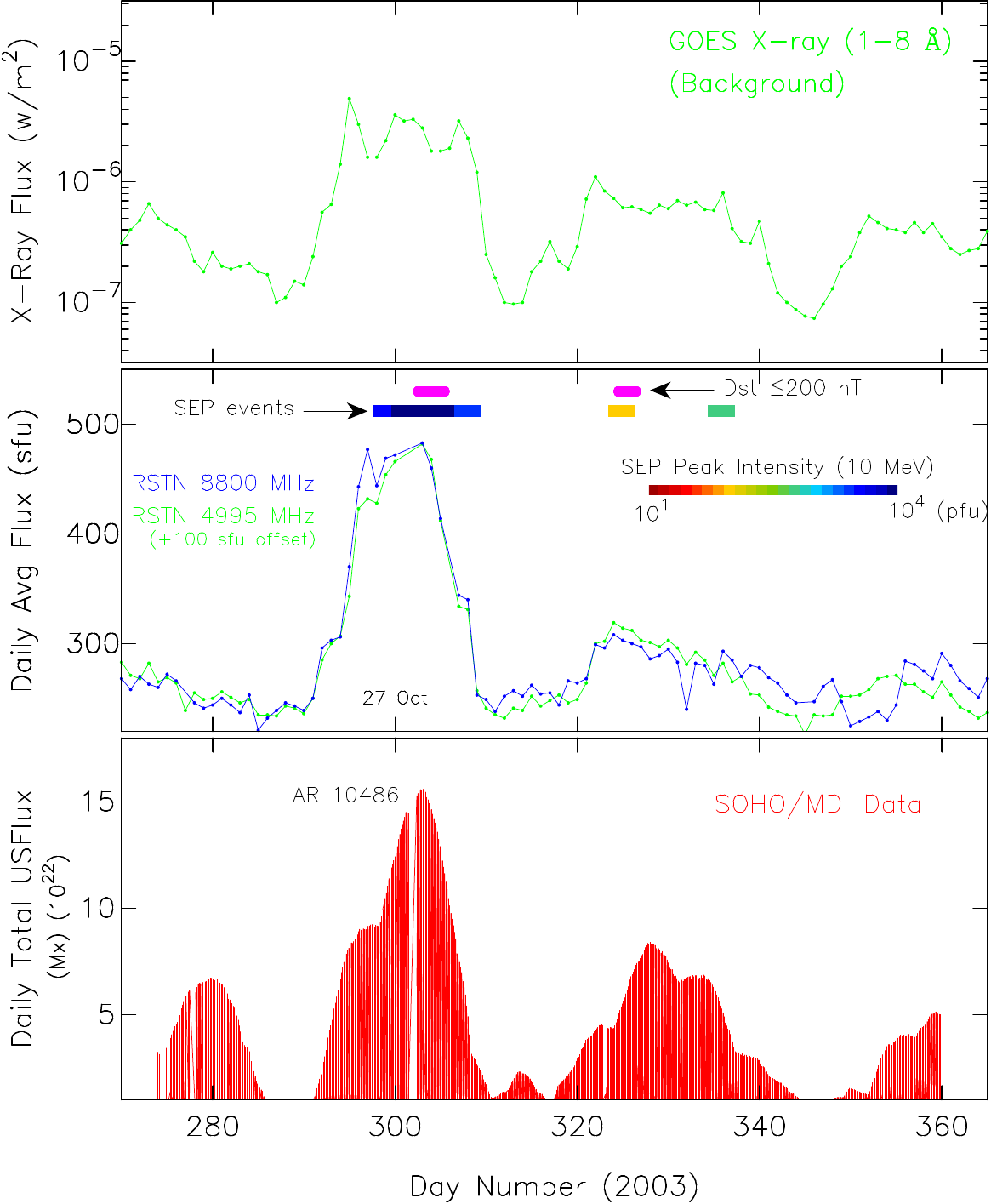}
        \hspace*{0.3cm} 
	\includegraphics[width=8.4cm]{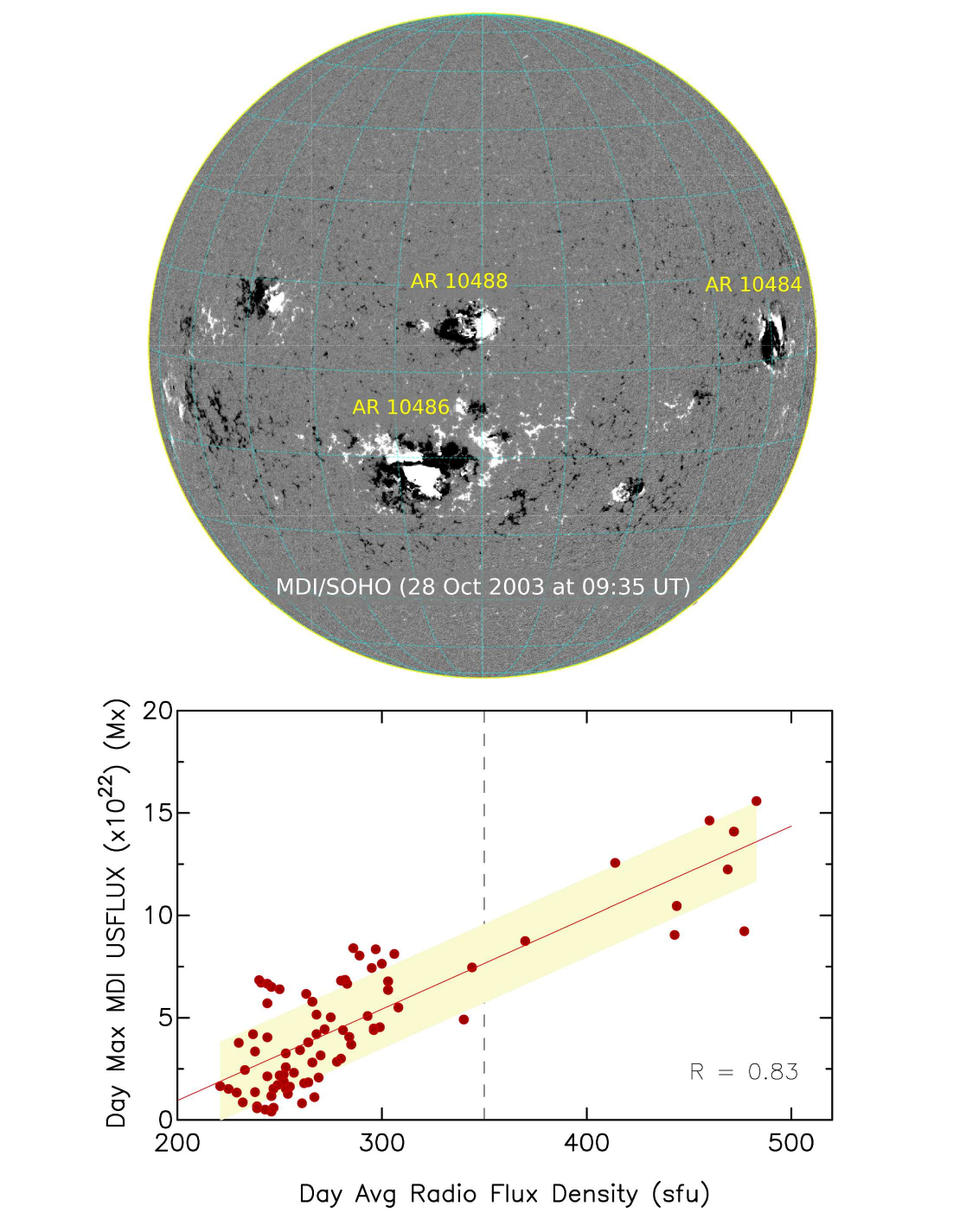}
        \vspace*{-0.2cm} 
\caption{
	(Left) Temporal evolution of the total magnetic flux (USFLUX) from SOHO/MDI 
	(bottom panel), radio flux density at 8800 MHz from RSTN (middle panel), and 
	X-ray background flux from GOES (top panel) for October--November 2003. In 
	the radio flux panel, the flux 
	density measured at 4995 MHz is over plotted with an upward offset of 100 
	sfu. (Right, top) MDI/SOHO magnetogram on 28 October 2003. The large complex 
	AR \#10486 is located in the south-east quartern of the disk. (Right, bottom) 
	Correlation between the daily maximum MDI USFLUX and the radio flux density 
	at 8.8 GHz. The $\pm$1-$\sigma$ level, shown by the shaded area, indicates a 
	confidence limit of more than 95{\%}.
	}
\label{fig_5}
\end{figure*}

The magnetograms obtained from SOHO/MDI and SDO/HMI are used to derive magnetic
parameters of active regions respectively with the following tools:
($i$) Space-Weather MDI Active Region Patches (SMARPs, \citealt{bobra2021}) and 
($ii$) Space-weather HMI Active Region Patchs (SHARPs, \citealt{bobra2014}).
In the case of SHARP, the field parameters are calculated from the high-resolution 
HMI photospheric vector magnetogram data and the SMARPs parameters are limited by 
the MDI's line-of-sight component of the magnetic field. The composite magnetic
field data, for specific periods discussed in Section 4, have been obtained 
from Joint Science Operations Center (JSOC).\footnote{\url{https://jsoc.standord.edu}}. 
For each period, values of line of sight unsigned 
magnetic flux for 6-hour, 12-hour, and day intervals of MDI (or HMI) magnetograms 
are obtained. The total unsigned flux (USFLUX) has been compared with the radio 
flux density and X-ray background emission. Specifically, while examining the 
radio data of the intense solar eruption period during May 2024, we also compare 
the additional parameters, the total photospheric magnetic free energy density 
(TOTPOT), the total unsigned current helicity (TOTUSJH), and 
the total unsigned vertical current (TOTUSJZ). These parameters are computed as 
discussed in \cite{bobra2014, bobra2021}: 
\begin{enumerate}
\item \text{USFLUX}: $\Phi = \Sigma |B_z|~dA~~{\text~[\rm Mx]} $, 
\item \text{TOTPOT}: $\rho_{\text{tot}} \propto \Sigma (B_{\text{Obs}} - B_{\text{Pot}})^2 \,dA~~{\text~[\rm erg~cm^{-3} ]}$,
\item \text{TOTUSJH}: $H_{c_{\text{total}}} \propto \sum |B_z \cdot J_z|~~{\text~[\rm G^2~m^{-1}]}$, and
\item \text{TOTUSJZ}: $J_z = \Sigma |J_z|~\,dA~~{\text~[\rm A]}$.
\end{enumerate}
The $B_z$ is the absolute value of the magnetic field component normal (perpendicular) 
to the solar surface, \(B_{\text{Obs}}\) and \(B_{\text{Pot}}\) are the observed 
magnetic field vector and potential field vector, and $J_z$ is the vertical component 
of the electric current density. 
The USFLUX parameter, among others, serves as a key indicator of the eruptive character 
of CMEs and SEP events \citep{kosovich2024, newman2025}. 
The gradual rise in USFLUX indicates the emergence of new magnetic flux, signaling the 
accumulation of free magnetic energy within the active region.

For example, the daily USFLUX values observed over a solar cycle remarkably agree with 
the radio fluxes observed at 10.7 cm \citep[e.g.,][]{svalgaard2016}. 
This correlation shows the significance of radio microwave measurements in 
understanding the overall evolution of magnetic activity on the Sun.

\section{Periods of Impactful Space Weather Events}
\label{sec:section_4}

In this section, we systematically examine the development of photospheric magnetic fields 
and their empirical correlation with multi-frequency radio emissions. Cross-correlating 
continuous magnetogram records with radio flux profiles helps establish the physical coupling 
between surface magnetic complexity and upper-atmospheric energy dissipation. Our analysis 
spans a broad spectrum of solar activity, from quiescent baseline states to ultra-intense, 
fast eruptions. 

We examine the temporal evolution of the total unsigned magnetic flux (USFLUX), along with 
photospheric parameters derived from MDI and HMI magnetograms, to gain insights into the 
energy storage and release mechanisms within solar active regions. This approach helps to 
identify the accumulation of magnetic shear, flux emergence, and cancellation, serving as 
a key indicator of flaring activity. Ultimately, we demonstrate how these co-evolving magnetic 
and radio signatures serve as precursors to space weather events that impact the near-Earth 
magnetosphere-ionosphere system and the wider heliosphere.

\subsection{Super Storms of October--November 2003: NOAA AR \#10486}

In the declining phase of Solar Cycle 23, the period of October--November 2003 was 
marked by a series of extremely intense flares—including the major X28 event—and 
associated energetic CMEs and extreme SEP events. The largest SEP event occurred 
on 28 October 2003, disrupting orbiting spacecraft and resulting in significant 
stratospheric and mesospheric ozone depletion due to the enhanced production of 
odd-hydrogen ($\text{HO}_x$) radicals (\citealt{degenstein2005}). Severe 
geomagnetic storms also caused significant impacts on Earth-based infrastructure, 
including power grids, airline flight routing, and GPS navigation systems 
(\citealt{gopal2005}).

During this period, three active regions (ARs)—AR 10484, AR 10486, and AR 10488—played 
a prominent role. Most of the major eruptions originated from AR 10486, which rotated onto 
the eastern limb of the Sun on 23 October. It initially exhibited a relatively simple $\beta$ 
magnetic configuration; however, within a few days, it evolved into an extremely complex, 
non-potential $\beta$-$\gamma$-$\delta$ state \citep{dun2007}. In Figure~\ref{fig_5} 
(right, top panel), the MDI/SOHO magnetogram taken on 28 October 2003 shows these active 
regions on the solar disk. The large AR 10486 displays a highly complex, mixed-polarity 
structure, with its area exceeding
2100~millionths of a hemisphere (MH). The analysis of a sequence of SOHO/MDI magnetograms, 
though limited by line-of-sight observations, provides a foundational understanding of the 
evolution during this period and reveals the high magnetic flux responsible for the explosive 
eruptions.

Figure~\ref{fig_5} (left, bottom panel) displays the time evolution of the 
unsigned magnetic flux (USFLUX) obtained from the MDI data 
for the period from 1 October (day of year 274) through the end of 2003. 
This figure also includes the X-ray background flux (top panel) and the 
daily average of the slowly varying radio flux densities at 4995 and 
8800~MHz (middle panel). The 4995~MHz flux curve has been shifted upward 
by a fixed offset of 100~sfu to show the tracking trends observed at both 
frequencies. The large magnetic flux measured during the disk passage of 
AR 10486 reveals a gradual accumulation of field strength and stored 
magnetic energy responsible for the extreme flares and CMEs. The USFLUX 
distribution of AR 10486 rose to approximately 
$\sim15 \times 10^{22}\text{ Mx}$ at its fully developed stage. 

The peak photospheric magnetic field strength for AR 10486 was estimated 
to exceed 3000~G. Notably, when the active region's field strength peaked 
($>3000$~G), the MDI instrument digitally saturated \citep{mason2010}. 
Vector magnetogram analysis revealed a total non-potential free magnetic 
energy storage of $\sim 6 \times 10^{33}\text{ ergs}$ prior to the giant 
X28 flaring episode on 28 October and the subsequent X10 flare on 29 
October 2003 \citep{metcalf2005, lozitsky2009}. Ultimately, this region 
released seven X-class and 20 M-class solar flares.

In Figure~\ref{fig_5}, the growing pattern in USFLUX during the disk passage 
of AR 10486 correlates with both the X-ray background intensity and the 
slowly varying radio flux densities. However, the enhancement in radio 
flux was more pronounced, rising $\sim$120{\%} above the background level. 
This indicates a heavily enhanced plasma temperature, density and magnetic 
field topology within the active region atmosphere. In principle, radio 
fluxes at these microwave frequencies serve as diagnostic indicators of 
the local field strengths and electron environments involved in extreme 
eruptive events.

In the middle panel of Figure~\ref{fig_5}, the periods of SEP events and 
intense geomagnetic storms are indicated by color-coded bars above the 
radio flux plots. When the development of AR 10486 peaked, intense SEP 
events with a peak proton flux of $\sim$29500~pfu occurred in association 
with the extreme eruptions.

In the right-side of Figure~\ref{fig_5}, the plot between the day maximum 
USFLUX and the slowly varying background radio flux density at 8800~MHz 
demonstrates a strong correlation ($R = 83\%$). This suggests that 
photospheric flux emergence directly drives magnetic energy development 
between the chromosphere and low corona.  Thus, radio measurements 
at frequencies below 10~GHz offer a vital diagnostic capability, helping 
to identify the potential for extreme space weather events up to half a 
day to a day prior to their onset.

In the next example, a comparison of magnetic flux with radio and X-ray measurements 
is shown for a longer period of 120 days in 2002.

\begin{figure*}[t]
\includegraphics[width=8.4cm]{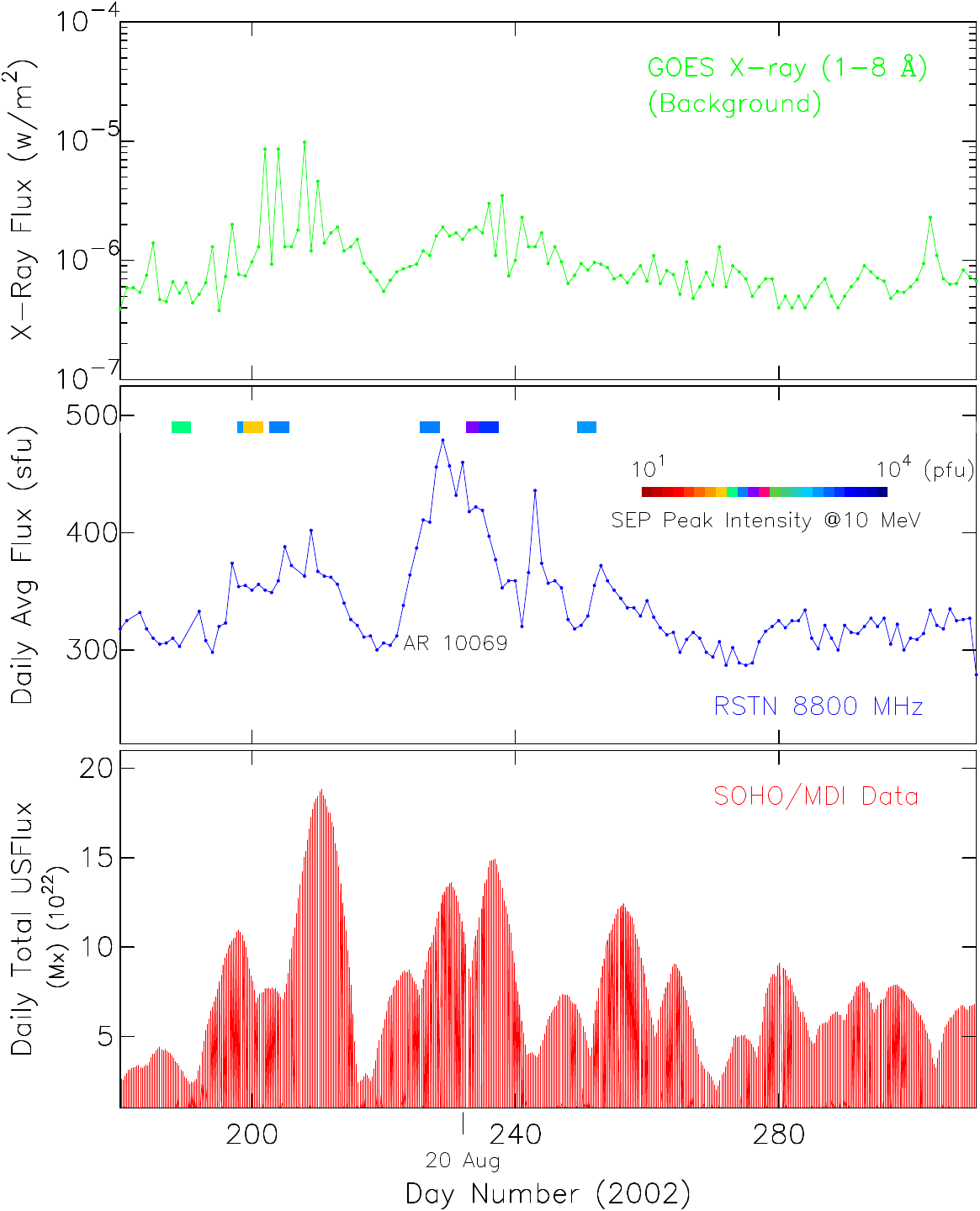}
\hspace*{0.025\textwidth} 
\includegraphics[width=7.9cm]{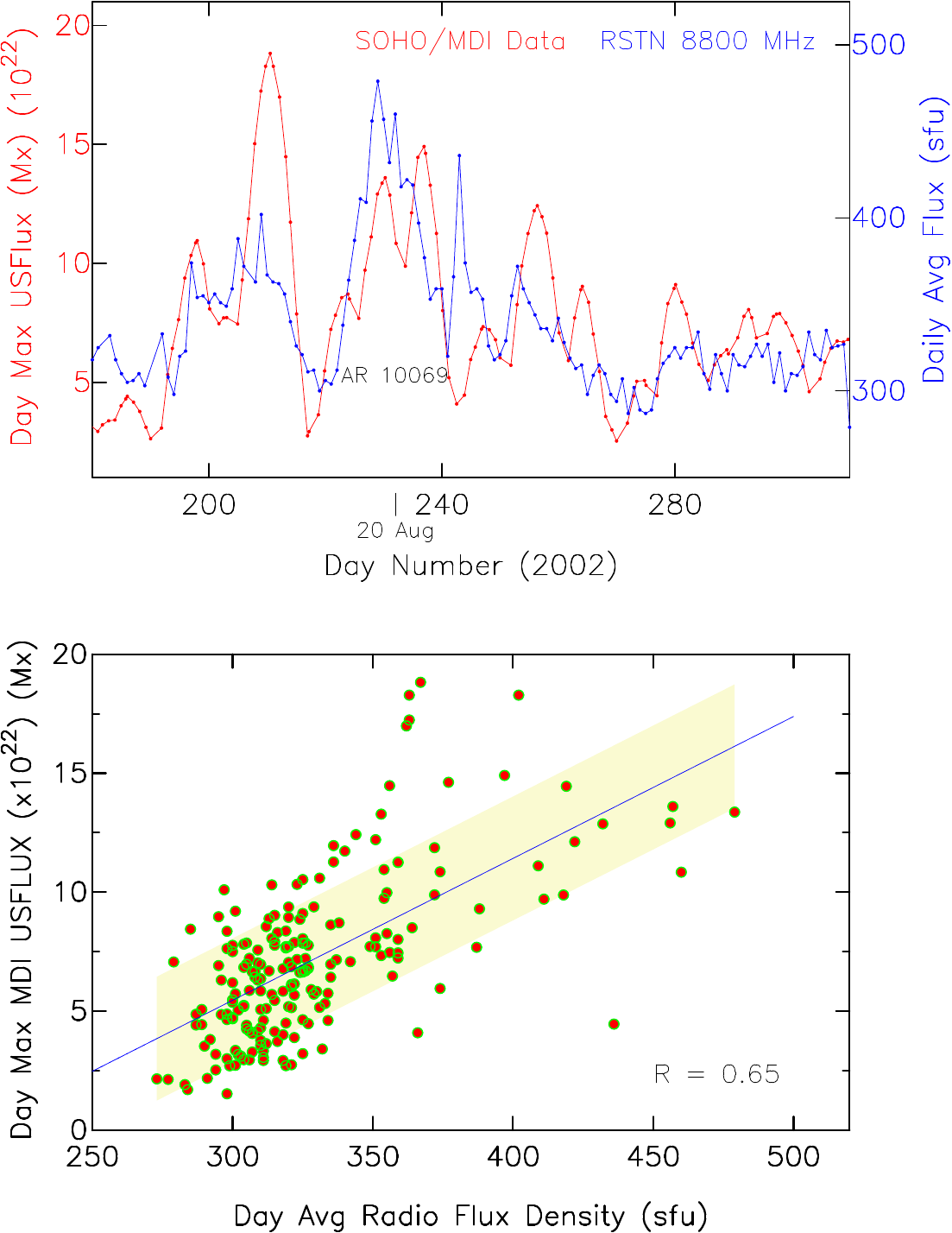}
\caption{
	(Left) Temporal evolution of USFLUX from MDI/SOHO (bottom panel), slowly varying radio 
	flux density at 8800 MHz from RSTN (middle panel), and GOES 1--8~\AA\ background flux 
	(top panel) during the second half of 
	2002 (day numbers 180 to 310). Color-coded bars above the radio flux curve (middle 
	panel) indicate individual solar energetic particle (SEP) events. (Right) Overplotted 
	and radio flux (top panel) and their corresponding correlation plot (bottom panel).
	} 
\label{fig_6}
\end{figure*}

\subsection{Intense Solar Activity in the Second Half of 2002}

During the second half of 2002, solar activity was at the secondary peak of Solar 
Cycle 23. We analyze the magnetic flux and radio flux observations from day number 
180 to 310 (29 June to 6 November 2002). This period was characterized by a diverse 
variety of active regions (ARs)—ranging from quiescent to highly concentrated, 
complex regions—and frequent flaring activity. The numbered NOAA active regions 
ranged from AR 10015 to AR 10185, releasing 12 X-class and $\sim$130 M-class flares. 
Specifically active regions, such as AR 10030, AR 10036, and AR 10039 (in July), AR 10069 
(in August), as well as AR 10162 and AR 10176 (in October), were large and possessed 
complex $\beta$-$\gamma$-$\delta$ magnetic configurations that were responsible for 
fast CMEs.

The X4.8 flare event on 23 July, which occurred in AR 10039, exhibited high-energy 
phenomena, including the 2.223~MeV neutron capture gamma-ray line and the 511~keV 
electron-positron (antimatter) annihilation line \citep{lin2003, hurford2003}. 
When this event occurred, the AR 10039 was in the initial developing stage 
($\beta$ magnetic configuration), 
located at heliographic coordinates S13E72, but the associated CME was high speed 
with a linear speed of 2285~$\text{km/s}$ \cite[[e.g.,][]{raymond2003, lugas2009}. 
Although 14 SEP ($\ge$10~MeV protons) events occurred were detected during this 
interval, most were weak ($<$50~pfu); only events on 16 July (234~pfu), 24 
August (317~pfu), and 7 September (208~pfu) exhibited considerable intensity. 
The SEP events that occurred in August were large but unusually impulsive 
\citep{leske2003}. 
Additionally, the overall geoeffectiveness during the second half of 2002 was 
notably low \citep{cane2003, moon2005, brigitte2020}.

Figure~\ref{fig_6} (left) displays the daily USFLUX from SOHO/MDI (bottom 
panel), the slowly varying radio flux at 8800~MHz (middle panel), and the X-ray 
background flux at 1--8~\AA\ (top panel). Between 20 and 25 July, the magnetic 
flux remained $\le 10 \times 10^{22}\text{ Mx}$, but the X-ray background intensity 
was significantly enhanced and showed violent fluctuations; this time window 
encompasses the high-energy event observed on 23 July. The USFLUX maximized around 
29 July at $\sim 18 \times 10^{22}\text{ Mx}$. When AR 10069 was crossing the solar 
disk (approximately 12 to 25 August), the USFLUX 
was about $\approx 15 \times 10^{22}\text{ Mx}$, 
and the associated radio flux density rose $\sim$60{\%} above the baseline level
(the maximum of radio flux). As 
marked in the radio flux plot, SEP events of moderate to high intensity were observed 
when the microwave emission increased above the background level.

Figure~\ref{fig_6} (right) shows the daily maximum USFLUX overplotted on the radio 
flux measurements (top panel), yielding a correlation coefficient of $R = 0.65$ 
(bottom panel). Some of the peaks observed in the magnetic flux data do not show 
one to one correspondence with the microwave intensity profile.  Enhanced radio 
flux above the background ($>300$~sfu) was consistently observed when the USFLUX 
exceeded the $\sim10 \times 10^{22}\text{ Mx}$ threshold. 
However, during this specific period, the increase in radio flux remained 
$\le$50{\%} above the baseline level. As shown for the October--November 2003 events 
(Section 4.1) and the May 2024 events (Section 4.3), when the radio flux density 
enhancement increases well above the baseline level ($\ge$50{\%}), intense SEP events 
and severe geoeffective storms are typically observed.

\begin{figure}[t]
	\centering
        \includegraphics[width=7.0cm]{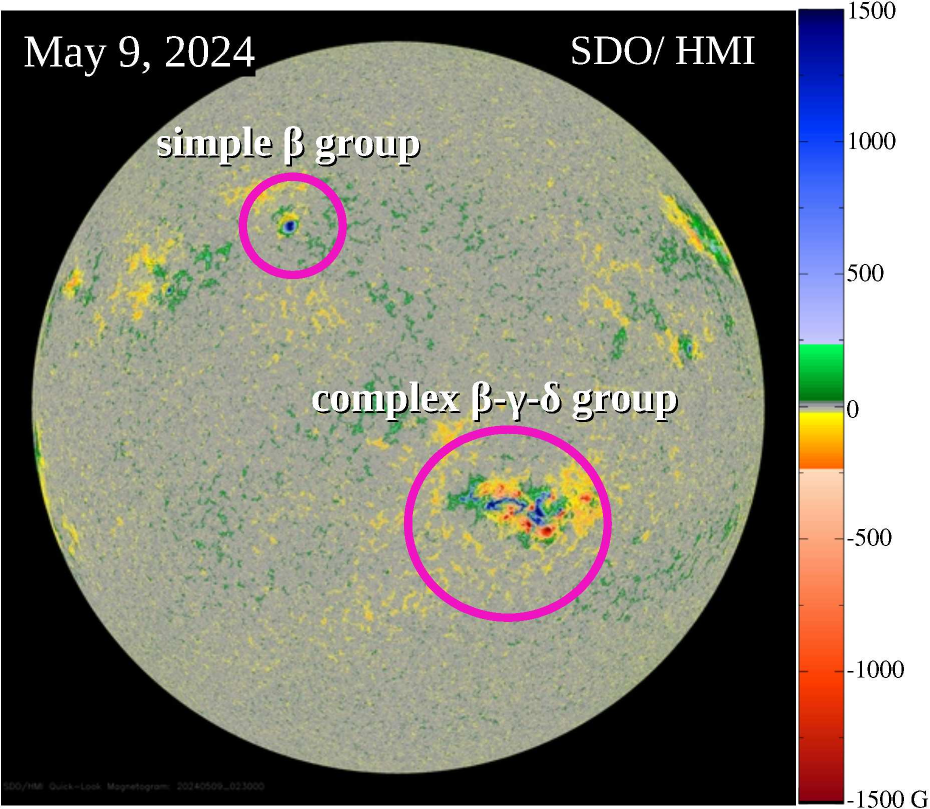}
	\caption{HMI/SDO magnetogram image on 09 May 2024. Two active regions, 
	a simple \(\beta \)-type (AR~13667; N26E20) and a complex 
	\(\beta \)-\(\gamma \)-\(\delta \) sunspot group  (AR~13664; S19W30), 
	are marked. }
\label{fig_7}
\end{figure}

\begin{figure*}[t]
\centerline{
	\includegraphics[height=11.8cm]{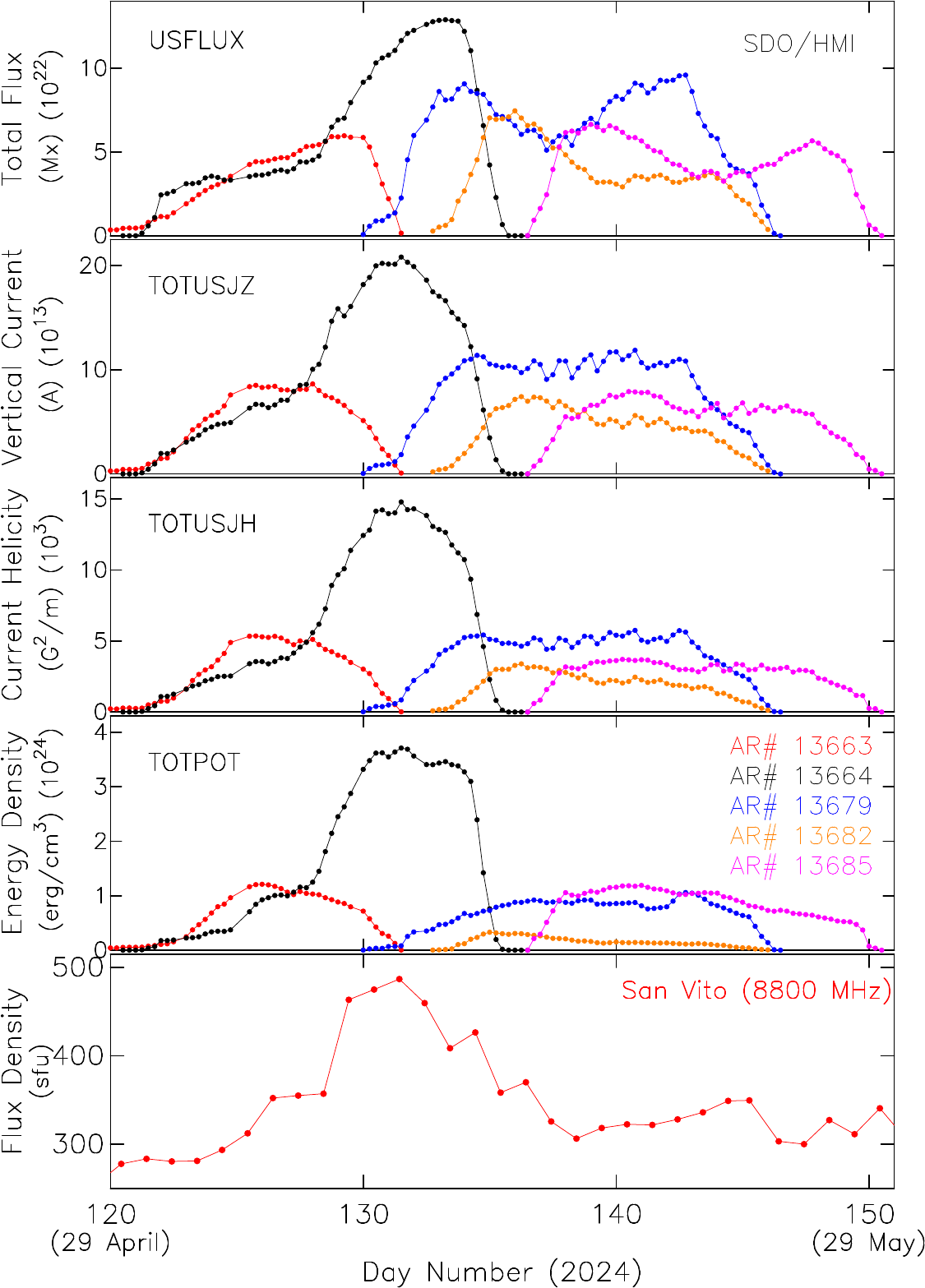}
	\includegraphics[height=11.8cm]{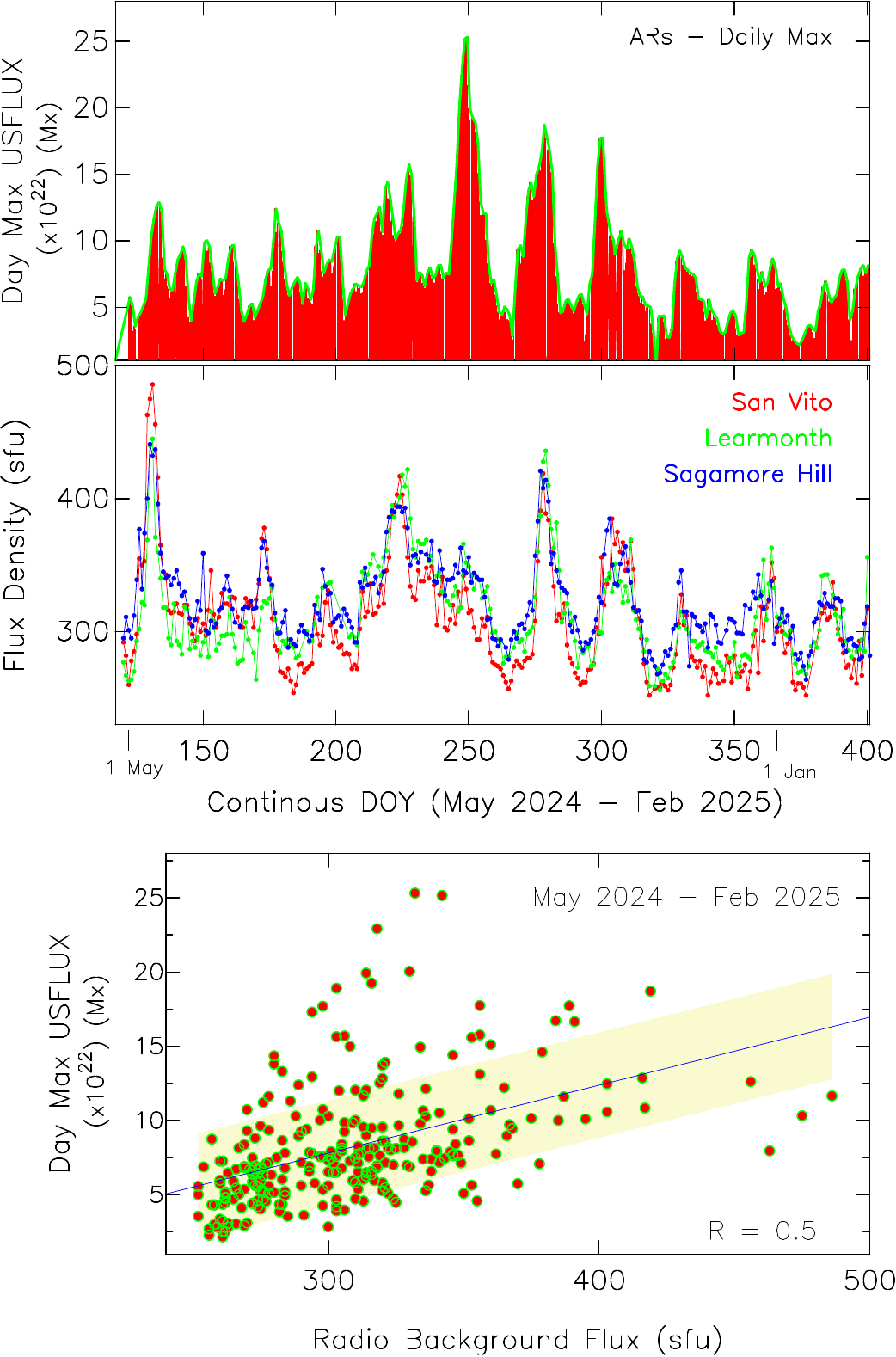}
           }
\caption{
         (left) Temporal evolution of SHARP parameters of five active regions and the daily average 
	microwave intensity at 8800 MHz. (Right) Plots for 280 days of data (starting from 29 April 
	to 03 February 2025). Day maximum USFLUX (top panel) and the background radio flux measurements 
	at 8800 MHz (middle panel) from three RSTN stations (San Vito, Learmonth, and Sagamore-Hill 
	observatories). Correlation between USFLUX and radio flux (bottom panel).
	}
\label{fig_8}
\end{figure*}

\subsection{Active Region \#13664: Intense Events During May 2024}

During 1--14 May 2024, NOAA ARs 13663 and 13664 dominated the solar disk. On 1 
May, AR 13663 was located at heliographic coordinates N25E25; it was initially 
small, with a simple $\beta$-type magnetic configuration. It quickly developed 
into a $\beta$-$\gamma$ region by 2 May and attained a $\beta$-$\gamma$-$\delta$ 
configuration by 4 May, though its area grew to a limited maximum of 
$\sim$600~MH. In contrast, AR 13664 was located at coordinates S18E50 on 2 May 
2024, initially exhibiting a small area and a simple $\beta$-type configuration. 
It rapidly evolved into a massive and highly complex $\beta$-$\gamma$-$\delta$ 
region by 6 May, maintaining this high magnetic complexity until it rotated past 
the western limb of the Sun. This structural complexity (non-potentiality) was 
driven by magnetic interactions with an intrinsically complex, emerging nearby 
subregion, AR 13668 \citep[e.g.,][]{jarolin2024, kontogiannis2024, romano2024}. 
The evolution and complexity of AR 13664 were remarkably similar to those of 
the super active region AR 10486 from October--November 2003 (Section 4.1). 
During its disk crossing, AR 13664 produced 11 X-class flares (in addition to 
an X8.7 flare that erupted as it rotated behind the western limb) and 52 
M-class flares. The associated CMEs were wide and fast, and the SEP events 
reached a moderate maximum intensity of $\sim$100~pfu at energies $\ge$10~MeV 
\citep{kontogiannis2024, hayakawa2025}.

Figure \ref{fig_7} displays the HMI/SDO magnetogram on 09 May 2024. The small 
circle marked in the figure is a simple \(\beta \)-type AR~13667 (at N26E20). The 
well-developed, complex \(\beta \)-\(\gamma \)-\(\delta \) AR~13664 (at S19W30)
is shown by a larger circle. The peak photospheric magnetic field strength of 
AR 13664 was exceptionally high, routinely reaching 3500 to 4500 G in its highly 
sheared core. The intense high field exceeding 4000~G would move the heights 
of $B_{5\text{ GHz}} \approx 600 \text{ G}$ and 
$B_{8.8\text{ GHz}} \approx 1050 \text{ G}$ upward by about $\ge 10${\%} 
\citep[e.g.,][]{jarolin2024, romano2024, dikpati2025}.

In Figure~\ref{fig_8} (left), the following magnetic parameters, calculated using 
the SHARP for the HMI magnetograms \citep{bobra2014}, are plotted:
(i) total unsigned magnetic flux (USFLUX), 
(ii) total unsigned vertical current (TOTUSJZ),
(ii) total unsigned current helicity (TOTUSJH), and
(iv) total photospheric magnetic free energy density (TOTPOT).
This plot shows the temporal evolution of the above magnetic parameters for five active 
regions, ARs 13663, 13664, 13679, 13682, and 13685 in the period between 29 April to
30 May 2024. In the case of AR 13664, from its appearance at the east limb of the Sun 
to its rotation back to the west limb, the magnetic parameters have evolved to peak
values. 
The growth rate of magnetic flux and current parameters appears to follow the similar 
trend until their peak around 12 May. However, the energy density (TOTPOT) peaked
about two days earlier compared with the other parameters. Moreover, its peak compared 
with other active regions was high. At the fully developed stage, the USFLUX value 
reached a maximum of approximately $13 \times 10^{22}\text{ Mx}$. In synchronization with 
the magnetic evolution, the radio flux at 8800 MHz also shows temporal 
evolution, increasing above the background (obtained from the RSTN San Vito observatory). 
However, the radio fluxes for crossing of other active regions stayed close to the background level.
Specifically, during the intense period of eruptions, 06 May -- 13 May 2024 (day number 
range of 127 -- 134), the increase in the radio flux has been $\sim$75~{\%} above the 
background level.  Such an enhancement is uniquely remarkable;
a similar increase has been observed in the October-November 2003 
intense storm period (refer to Section 4.1). It is noteworthy that this unique high 
field activity of AR 13664 caused the strongest geomagnetic storm since 2003 November, with a 
peak $Dst$ index of -406 nT.

The right-hand panel of Figure~\ref{fig_8} presents the daily maximum USFLUX 
(top panel) and the background solar radio flux measurements at 8800~MHz 
(middle panel) obtained from three RSTN stations 
(the San Vito, Learmonth, and Sagamore Hill observatories). These data span 280 
days, from 29 April 2024 to 3 February 2025. As indicated by the temporal 
variations in magnetic flux, this period includes varying levels of solar 
activity. The daily maximum USFLUX values peaked at approximately 
$\sim 25 \times 10^{22}\text{ Mx}$ around day 250, reaching nearly twice the 
peak value observed in AR 13664. However, this substantial magnetic increase 
did not produce a corresponding enhancement in the radio flux; conversely, for 
AR 13664, the radio emission rose to its highest recorded level. 

Because the 
radio flux exhibited comparatively minor increases during certain periods of 
elevated USFLUX, these specific intervals were associated with less eruptive 
or non-impactful events.  This is illustrated in Figure \ref{fig_8} (bottom 
panel), which shows the correlation between magnetic flux and the radio measurements 
at 8800 MHz.  A correlation coefficient of about $\sim$50{\%} is mainly because of most 
of the high magnetic flux points systematically deviated in the upward direction above 
the correlation line.  This behavior clearly demonstrates that while magnetic 
flux development is a precursor, a significant rise in radio flux well above 
the background level is a crucial indicator of elevated plasma temperature, 
which serves as a key requirement for impactful coronal eruptions. Thus,
the monitoring of microwave radio emission (at 5-10 GHz) well serves as a better 
indicator of the onset of severe space weather eruptions \citep[e.g.,][]{mano2023solar}.

\begin{figure}[t]
	\centering
        \includegraphics[width=7.8cm]{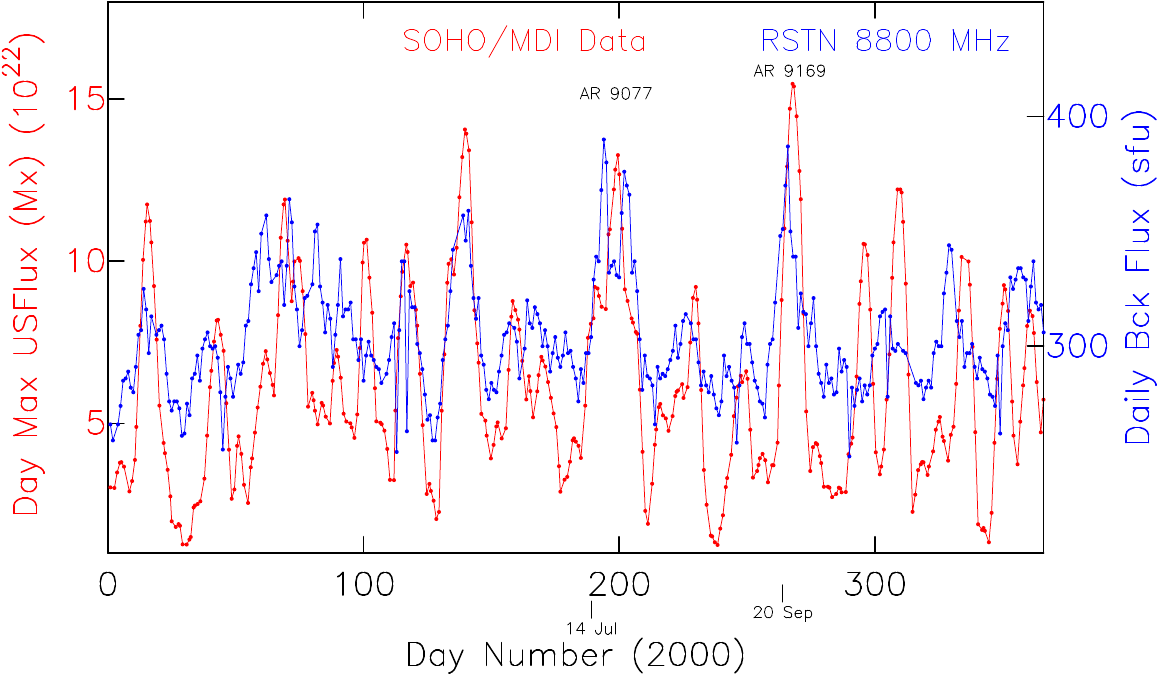}
\caption{
	Comparison of the daily maximum unsigned total flux (USFLUX) from SOHO/MDI 
	via SMARP (red) and the 8800 MHz background radio flux from the RSTN Sagamore 
	Hill Observatory (blue) during the year 2000.
	} 
	\label{fig_9}
\end{figure}

\subsection{Solar Cycle 23 Peak Activity: Evolution of Magnetic, Radio, and X-Ray Fluxes} 

The maximum of Solar Cycle 23 was characterized by remarkably high levels of magnetic 
activity (see Figures~\ref{fig_1} and \ref{fig_2}). The year 2000 marked the main peak 
of this cycle, featuring a distinct double-peaked maximum, intense CMEs, and severe 
space weather events that significantly impacted Earth's magnetosphere 
\citep[e.g.,][]{deToma2013}. 
Specifically, the monthly smoothed sunspot number reached its primary peak of 
$\sim$170 in April 2000, while the radio flux at 2.8~GHz (the 10.7~cm flux) exceeded 
200~sfu during this period of peak activity \citep[e.g.,][]{lefevre2011}. This interval 
was marked by some of the most intense geomagnetic storms on record, which caused 
recorded satellite anomalies and terrestrial power grid disruptions
\citep{huttunenhtt2002}.

The extreme space weather event on 14 July 2000 (the `Bastille Day event') remains one 
of the most thoroughly investigated eruptions of Solar Cycle 23; it originated from an 
X5.7-class flare accompanied by a fast, Earth-directed CME \citep[e.g.,][]{mano2001ApJ}. 
Additionally, a sequence of major eruptions between 24 and 26 November 2000 triggered 
secondary G5-class geomagnetic storms \citep[e.g.,][]{watanabe2003}. These powerful 
eruptions provided critical benchmarks for assessing the potential magnitude of 
catastrophic solar events in relation to the maximum free magnetic energy available 
within complex active regions \citep[e.g.,][]{wang2002}.

\begin{figure*}[t]
 	\centering
        \includegraphics[width=17.0cm]{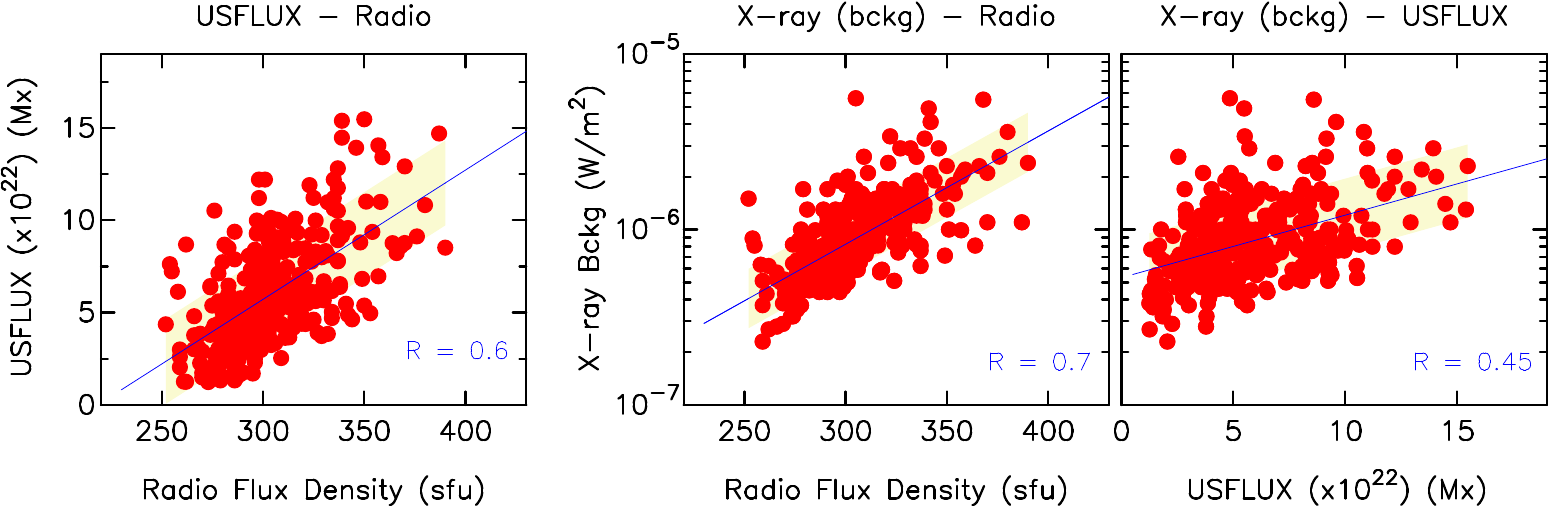}
\caption{
	Statistical correlations among the daily maximum magnetic flux, the X-ray 
	background intensity at 1--8~\AA\ and the radio background flux at 8800~MHz
	for the year 2000.
	} 
	\label{fig_10}
\end{figure*}

Figure~\ref{fig_9} displays the daily maximum USFLUX obtained from SOHO/MDI (red curve) 
alongwith the background radio flux at 8800~MHz (blue curve) recorded by the RSTN Sagamore 
Hill Solar Observatory. Three prominent peaks in the magnetic flux appear within the range 
of $\sim(13\text{--}16) \times 10^{22}\text{ Mx}$, which correlate with periods of enhanced 
radio flux. During the disk passage of AR 9077—the active region responsible for the intense 
geoeffective eruptions of mid-July 2000—the USFLUX and radio measurements tracked each other 
closely, consistent with the events analyzed in previous sections. However, the overall 
increase in the background radio flux remained $\lesssim$50{\%} above the baseline level, 
yielding a moderate overall correlation.

Figure~\ref{fig_10} evaluates the statistical correlations among the daily maximum magnetic 
flux, the X-ray background intensity at 1--8~\AA\ and the radio background flux at 8800~MHz
(also plotted in Figure~\ref{fig_3}). The X-ray background intensity displays a relatively 
weak correlation with the magnetic flux ($R = 0.45$), but correlates more strongly with the 
radio flux ($R = 0.70$). Meanwhile, a moderate correlation of $R = 0.60$ is obtained between 
the unsigned magnetic flux and the concurrent radio data.

\begin{figure}[b!]
 	\centering
        \includegraphics[width=8.2cm]{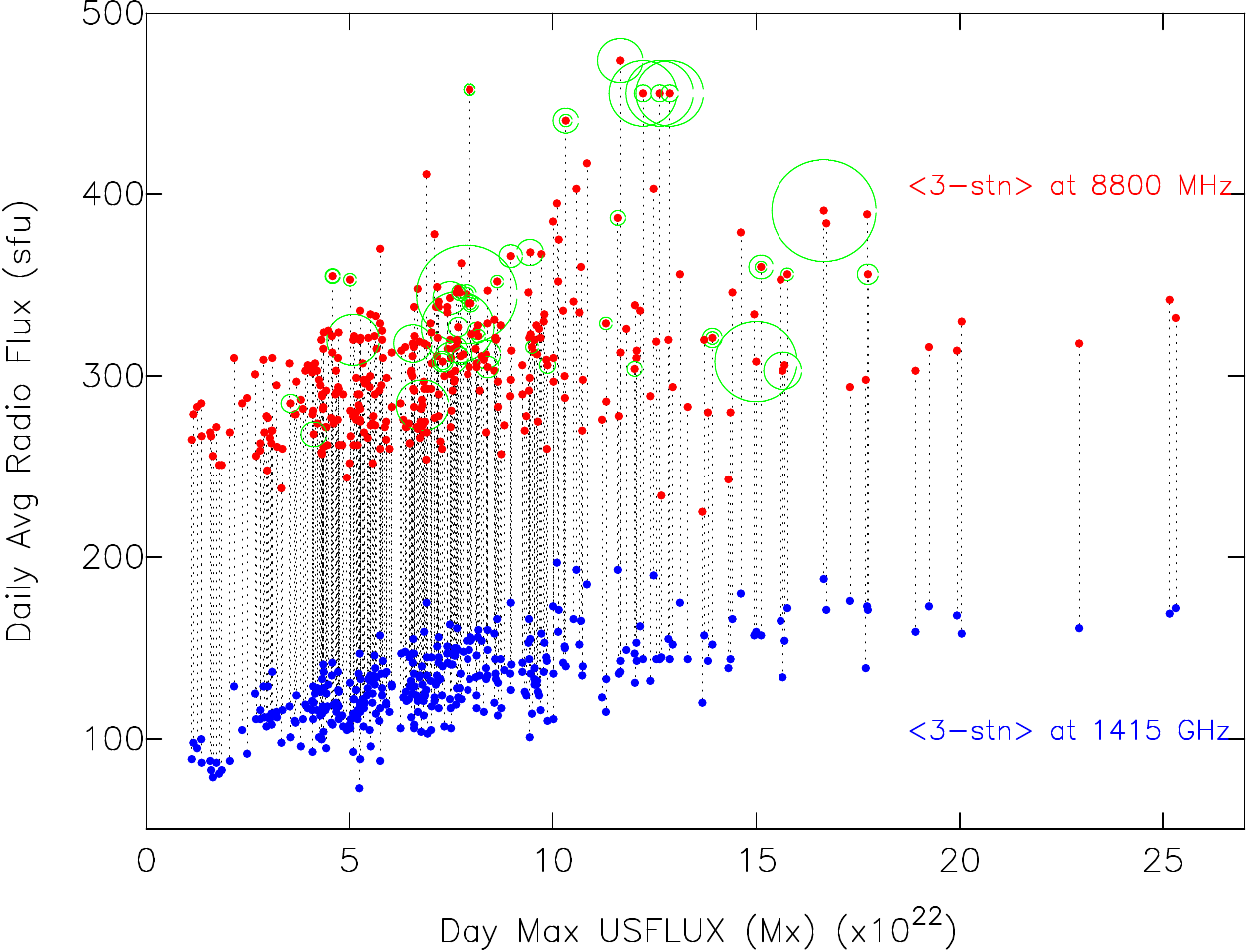}
	\caption{
	Correlation of SDO/HMI unsigned magnetic flux (USFLUX) with radio flux densities at
	1415 MHz (blue dots) and 8800 MHz (red dots) for the year 2024. Green circles mark 
	days with observed X-class flares (54 total), sized by intensity from X1 to X9. 
	Dotted lines connecting the 1415 MHz and 8800 MHz data points indicate the spectral 
	index; longer and shorter lines represent steeper and flatter spectra, respectively.
	}
\label{fig_11}
\end{figure}

\subsection{Radio Spectrum and Intense Flare Onset Signatures}

Radio spectral index analysis in the 5--9~GHz frequency range provides critical insights 
into the evolution of magnetic fields from the chromosphere to the low corona. Such an 
analysis enables the characterization of the magnetic field gradients responsible for 
driving large eruptions and SEP events (refer to Figures \ref{fig_3} and \ref{fig_5})
\citep[e.g.,][]{bastian1998}.

Figure~\ref{fig_11} compares the daily maximum magnetic flux from the HMI/SDO with the 
background radio flux densities at 1415 and 8800~MHz, obtained from three stations of 
the RSTN for the year 2024. The increasing trend observed for the 8800~MHz radio flux 
with respect to the magnetic flux is more prominent than that observed at 1415~MHz. 
This plot also includes 54 X-class flares observed during the year, which are 
superimposed on the 8800~MHz data points using green circles; the circle diameters 
scale linearly from the smallest representing an X1 flare to the largest representing 
an X9 flare.

The majority of these flares ($\sim$90{\%}) occurred when the radio flux exceeded 
350~\text{sfu} and the daily maximum magnetic flux was greater than 
$10 \times 10^{22}~\text{Mx}$. The average radio flux for these intense flare events 
is $\langle S_{8800} \rangle = 352~\text{sfu}$, which stands approximately 40{\%} above 
the background radio flux level. Concurrently, the average daily maximum magnetic flux 
of the host active regions is 
$\langle \mathit{USFLUX}_{\text{day\_max}} \rangle = 9.4 \times 10^{22}~\text{Mx}$.

As demonstrated by the historical intense active regions discussed previously, when the 
radio flux enhances by more than 70{\%} above the background level in correspondence with 
an increasing magnetic flux, the probability of occurrence of space-weather-impactful 
events rises significantly. The length of the line connecting the 1415 and 8800~MHz data 
points serves as an indicator of the typical spectral index. Crucially, a steep radio 
spectrum paired with a high flux at 8800~MHz correlates strongly with the occurrence of 
intense flare. These results, along with the examples presented in Figures~\ref{fig_3} 
and \ref{fig_5}, demonstrate the utility of the 5--10~GHz frequency range for tracking 
the development of eruptive active regions.

\subsection{Evolution of Total and Active Region Magnetic Flux}

\begin{figure}[t]
 	\centering
        \includegraphics[width=8.3cm]{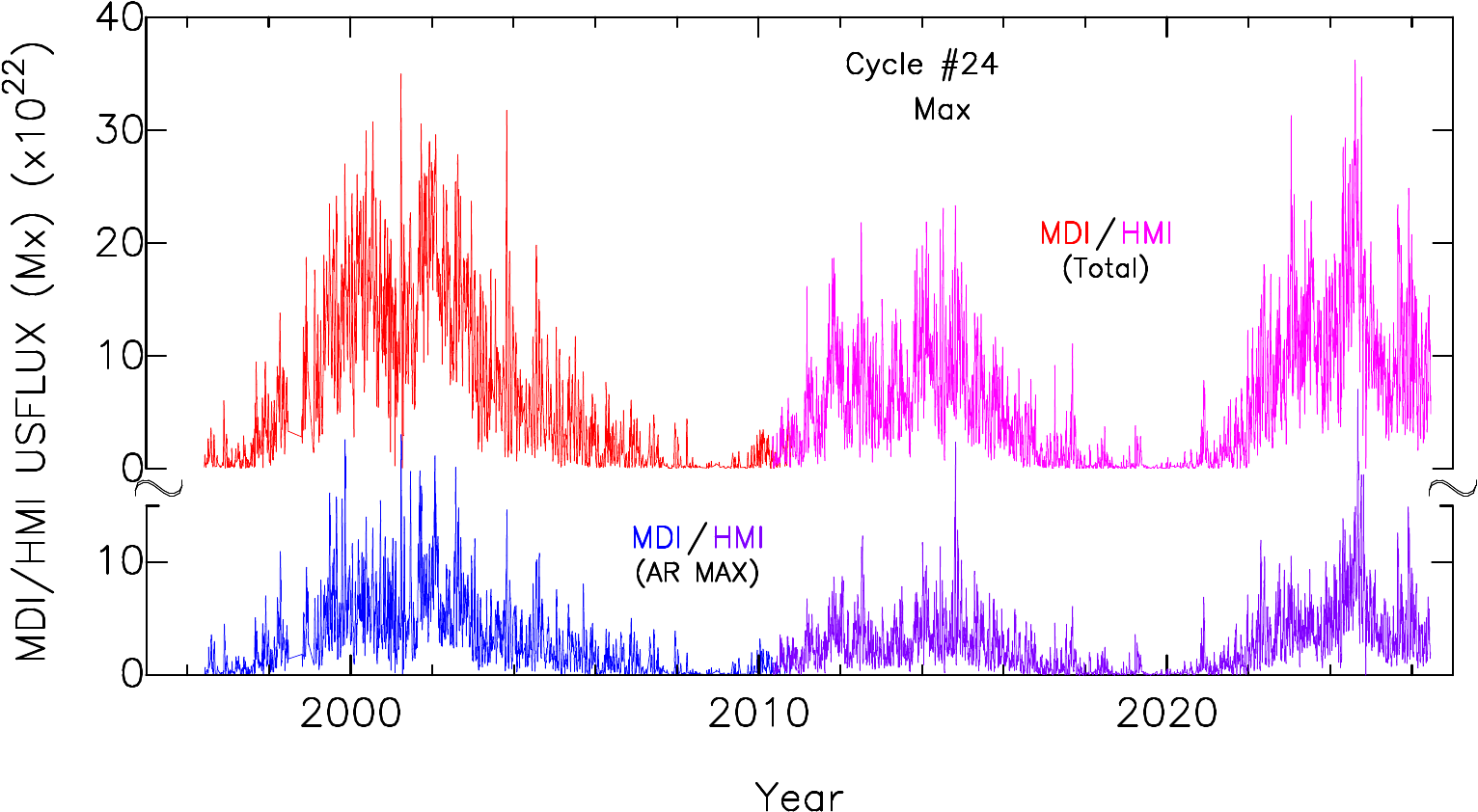}
\caption{
	Daily unsigned magnetic flux measurements from the SOHO/MDI and SDO/HMI space
	missions from May 1996 to June 2026. The top curve represents the total unsigned 
	flux integrated over the entire solar disk (USFLUX), whereas the bottom curve 
	denotes the daily maximum unsigned flux value observed within active regions. 
	The data transition from MDI to HMI instruments occurred in May 2010.
	}
\label{fig_12}
\end{figure}

Figure~\ref{fig_12} presents the daily disk-integrated total unsigned magnetic flux 
($\mathit{USFLUX}$) spanning a 30-year period from May 1996 to June 2026, utilizing 
data from the SOHO/MDI and SDO/HMI space missions. To maintain a continuous time series 
across Solar Cycles 23 through 25, the data transitions from MDI to HMI measurements in 2010.

The top panel of the figure displays the total magnetic flux integrated over the entire 
solar disk, which tracks closely with standard sunspot cycle data (refer to 
Figure~\ref{fig_1}) \citep[e.g.,][]{svalgaard2016}.
Conversely, the bottom panel illustrates the peak magnetic flux value observed within 
individual active regions present on the solar disk. Some portions of this peak magnetic 
flux curve—specifically during periods of solar maximum activity—diverge from the total 
disk-integrated flux curve. This decoupling trend indicates that the magnetic field 
evolution within individual active regions can vary significantly from global solar 
activity trends.

As demonstrated in the preceding sections, tracking the evolution of the maximum magnetic 
flux within active regions, particularly in correspondence with radio flux enhancements, 
provides a crucial onset signature for impactful eruptive events.

\subsection{SEP Event Intensity and Radio Flux}

The results of the previous sections demonstrate that as an active region evolves—leading to increased 
magnetic complexity and field strength—there is a corresponding rise in the associated radio emission. 
Specifically, for ARs 10486 and 13664 of 2003 (Section 4.1), the radio fluxes increased by more than 
75{\%} above the background level. 
Such conditions favored powerful eruptions, resulting in impactful, high-speed CME  and intense SEP 
events (see Sections 4.1 and 4.3). Driven by these findings, we examine the intensity of SEP events and 
their correlation with radio flux density.

We consider $\ge$10~MeV SEP events with peak intensities categorized into three distinct ranges for 
the period between 1985 and 
2025\footnote{\url{www.ngdc.noaa.gov/stp/space-weather/interplanetary-data/}}:
(i) ultra-high intensity ($I_{\text{peak}} \ge10^4$~pfu),
(ii) mid-intensity ($\ge10^3$ to $<10^4$~pfu), and
(iii) low-intensity ($\ge10^2$ to $<10^3$~pfu).
A total of 98 events were selected, consisting of 6 events in the first category ($\ge10^4$~pfu), 29 
events in the mid-intensity range, and 63 events in the low-intensity category.

\begin{figure}[t]
 	\centering
        \includegraphics[width=8.2cm]{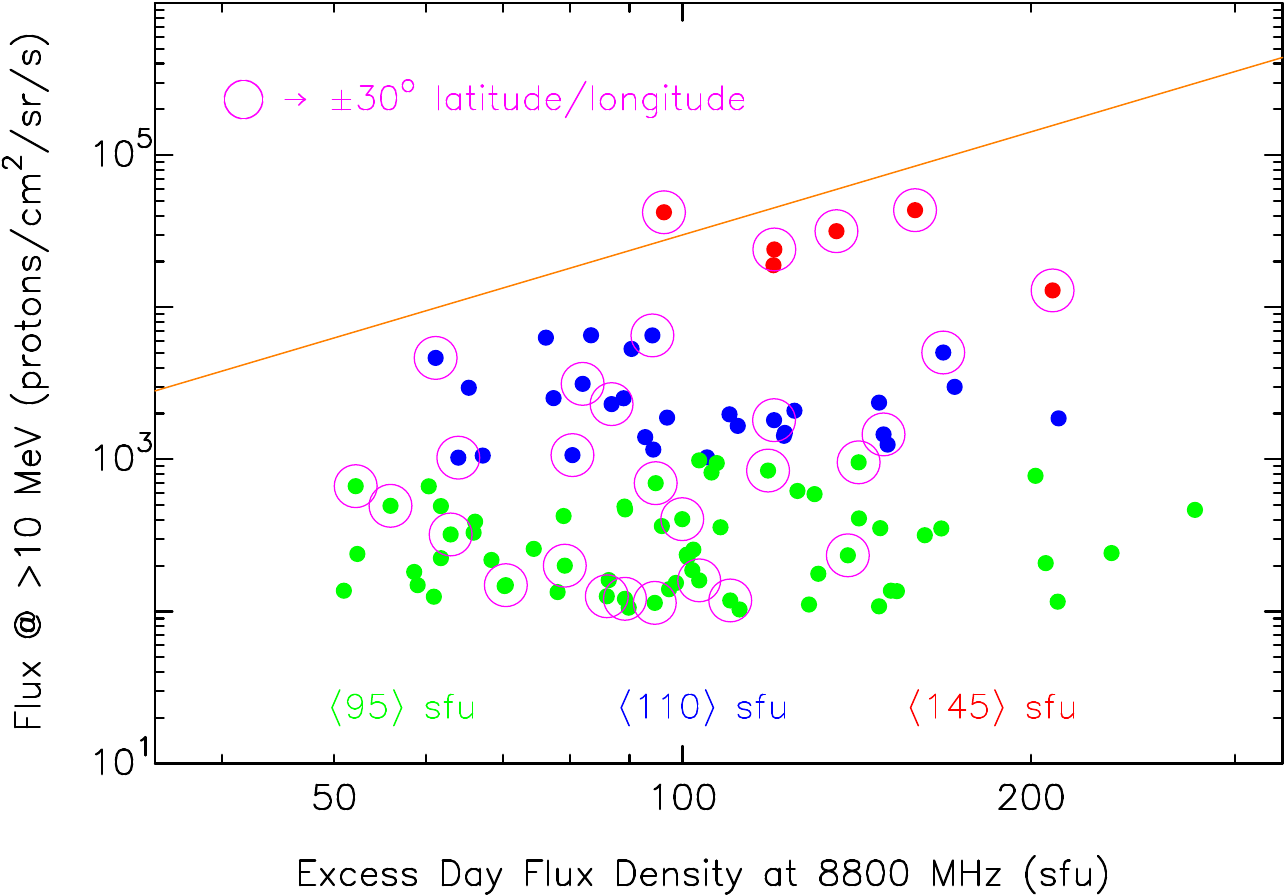}
    	\caption{Peak intensity of 98 SEP proton events plotted as a function of the daily 
	excess radio flux density at 8800~MHz (obtained from RSTN). The plot categorizes SEP 
	peak intensities into three ranges: 
	(i) $\ge 10^4$~pfu (red dots), (ii) $10^3 \le I_{\text{peak}} < 10^4$~pfu (blue dots), and 
	(iii) $10^2 \le I_{\text{peak}} < 10^3$~pfu (green dots). Encircled points represent source 
	events that originated within $\pm30^\circ$ of heliographic latitude and longitude relative 
	to the solar disk center. Each category average flux is indicated.}
\label{fig_13}
\end{figure}

Figure~\ref{fig_13} displays each event's peak proton intensity plotted as a function of the excess daily 
radio flux density at 8800~MHz. The excess daily flux represents the increase in radio emission above 
background levels; it is calculated by subtracting the background flux of the observation period from the
maximum flux contribution of the complex active region.

The six ultra-intense SEP events occupy the high excess flux regime (represented by red dots), spanning 
approximately 95 to 205~sfu with an average of $\sim$145~sfu. For the mid-intensity range (blue dots), 
the average excess flux is approximately 110~sfu, while the low-intensity range averages $\sim$95~sfu. 
As indicated by the threshold line, no ultra-high intensity event ($\ge10^4$~pfu) occurs when the excess 
flux is below 95~sfu. These results indicate that while lower-intensity events span the entire range of 
excess flux, high-intensity proton events exhibit a strong tendency to occur in association with complex 
active regions characterized by high magnetic fields and elevated plasma temperatures.

\section{Discussion and Summary}
\label{sec:section_5}

This paper provides an overview of the temporal evolution of solar magnetic fields across diverse 
levels of activity. Synthesizing data that spans from quiet solar minimum periods to extreme, 
super-storm eruptive phases has enabled the tracking of active region evolution. 
Specifically, the magnetic characteristics linked to the eruptive behaviors of several complex 
active regions---including the super-active regions of October--November 2003 and May 2024---have 
provided critical case studies for evaluating the limits of extreme space-weather events.

Continuous measurements of unsigned magnetic flux from the Michelson Doppler Imager (MDI) onboard 
the Solar and Heliospheric Observatory (SOHO) and the Helioseismic and Magnetic Imager (HMI) 
aboard the Solar Dynamics Observatory (SDO) satellite have provided the foundational baseline for 
analyzing active region evolution. These datasets have proven critical for identifying the onset 
signatures of impactful eruptions.

\subsection{Magnetic and Thermal Status of Active Regions}

To complement photospheric magnetograms, the routine microwave monitoring obtained from the US Air 
Force Radio Solar Telescope Network (RSTN) has filled a critical gap in coronal diagnostics. The 
longitudinal distribution of the multi-station RSTN system ensures continuous 24-hour tracking 
of the Sun. Observations at a range of gyroresonance frequencies (2--9~GHz) have enabled the 
precise mapping of local magnetic field strengths within the chromosphere and low corona where 
eruptive triggers originate.  Specifically, radio probing at 5--10~GHz penetrates 
deep downward into the upper chromospheric layers and allows the inference of the thermal 
conditions of the active region atmospheres. Coronal background conditions are simultaneously 
cross-calibrated using standard 1--8\,\AA\ X-ray intensity measurements.

Results on the evaluation of multiple active regions with varying magnetic configurations 
across distinct solar cycles reveal that a high level of unsigned magnetic flux 
($>10 \times 10^{22}\text{ Mx}$) can be sufficient to trigger space-weather-impactful eruptions. 
However, the co-existence of high magnetic flux and heavily enhanced plasma kinetic 
temperatures---signaled by excessive active region radio flux (5--10 GHz)---appears to be a requisite 
condition for producing the most powerful eruptions, including high-speed CMEs and intense SEP 
events.

Notably, routine co-observations have demonstrated that when an active region's magnetic flux 
increases to extreme levels (e.g., $>15 \times 10^{22}\text{ Mx}$), a corresponding enhancement 
in radio flux (5--10~GHz) strongly correlates with the onset of highly impactful space 
weather events. This coupled behavior implies severely elevated plasma temperatures, high core 
densities, and highly non-potential magnetic field topologies within the active region atmosphere. 
Consequently, microwave radio fluxes at $\sim$5--10~GHz serve as an invaluable diagnostic tool for 
assessing the local field strengths and electron environments driving extreme eruptive events.

These extreme atmospheric environments also favor the generation of ultra-large proton intensity
SEP events. While low-to-moderate intensity proton events occur across a broad spectrum of active 
region magnetic configurations, ultra-high intensity events (e.g., $I_{\text{peak}} \ge 10^4\text{ pfu}$) 
strictly require these highly complex, strong magnetic field topologies. These configurations generate the 
intense radio emissions that signify high kinetic temperature plasma suspended above the active region.

Currently, synchronized real-time monitoring of photospheric magnetic fields, X-ray backgrounds, 
and microwave emissions provides a robust framework for identifying and predicting intense eruption 
sites as they rotate from the east to the west solar limb. When these complex active regions approach 
the central meridian (within approximately $\pm30^\circ$), they pose a severe threat for releasing 
geoeffective, Earth-directed space weather events.                                                 

\subsection{Machine Learning Methods for Identifying Intense Eruptive Active Regions}

Accurate forecasting of intense solar flares remains essential to mitigate catastrophic impacts on 
technological infrastructure and to safeguard crewed space missions \citep[e.g.,][]{lanzerotti2001, 
camporeale2019}. 
Various machine learning (ML) models have been implemented over the last decade to forecast the 
arrival of solar disturbances, particularly SEP events, in near-Earth space. These models provide 
a vital operational window when triggered by early signatures of eruption onset, such as 
electromagnetic transient emissions \citep[e.g.,][]{nunez2011, giamini2021}. Specifically, 
incorporating the onset times of impulsive microwave bursts into these predictive frameworks has 
been shown to reduce false alarm rates and enhance prediction metrics for mitigating SEP hazards 
\citep[e.g.,][]{ludwig2018}.

Moreover, recent advancements have leveraged ML algorithms to isolate inherent magnetic field 
evolution patterns within HMI/SDO and MDI/SOHO datasets to probabilistically estimate flare 
occurrence rates and peak intensities \citep[e.g.,][]{newman2025}. While most current operational 
ML pipelines rely predominantly on standard photospheric magnetogram features---such as total 
unsigned flux, active region area, and current helicity \citep[e.g.,][]{deshmukh2023, 
WHITMAN2023}---the current state-of-the-art strongly suggests that reliable forecasting 
requires a more comprehensive approach that captures the thermodynamic state of the eruptive 
layers. This approach necessitates designing forecasting models capable of real-time execution 
that seamlessly unify data-driven inputs with empirical physics.

For instance, routine solar radio measurements in the 1--10~GHz frequency range track both 
localized plasma heating and the accumulation of free magnetic energy within active regions. 
Feeding these data streams directly into a neural network framework provides a vital 
thermodynamic metric. Operationally, this additional diagnostic stage, along with magnetogram 
and other coronal emission datasets, helps the ML algorithm discern whether a highly sheared 
active region is merely in a quiescent ``energy-storing'' phase or is actively transitioning 
into an eruptive state primed to launch a powerful flare, CME, and subsequent SEP event.

\subsection{Concluding Remarks and Future Directions}

By demonstrating the predictive synergy of combining photospheric magnetograms, microwave 
radio measurements, and background X-ray intensities, the next logical advancement for the 
community is the integration of these multimodal datasets into operational space weather 
prediction architectures. Incorporating high-spatial-resolution solar imaging at microwave 
frequencies, such as interferometric data provided by the Expanded Owens Valley Solar Array 
(EOVSA) \citep{gary2020b}, will significantly enhance the spatial fidelity and predictive 
accuracy of future frameworks. 

However, the well-known challenge is the rarity of super-storm events, which poses a 
significant hurdle for training unbiased deep learning models. Resolving this issue 
through physics-informed neural networks (PINNs) and cross-instrument radio calibration 
remains an open frontier. A comprehensive exploration and technical optimization of these 
multimodal ML pipelines remains beyond the scope of this review and will be addressed in a 
dedicated follow-up study.

\section*{Acknowledgements}

The author thanks the National Oceanic and Atmospheric Administration (NOAA) Space Weather 
Prediction Center (SWPC) and National Centers for Environmental Information (NCEI) for 
providing the sunspot data and Solar Energetic Particle (SEP) catalogs. He acknowledges 
the SDO data are courtesy of NASA/SDO and the Helioseismic and Magnetic Imager (HMI) 
science team. SOHO is an international collaboration between ESA and NASA; he thanks the 
Michelson Doppler Imager (MDI) team for the longitudinal magnetic field measurements.
U.S. Air Force Radio Solar Telescope Network (RSTN) for the multi-frequency radio patrol 
data. He also acknowledges support from NASA GSFC through the Cooperative Agreement
to the Catholic University of America in support of the Partnership for Heliophysics and 
Space Environment Research (PhaSER) under the grant 80NSSC21M0180.

\vspace{-1em}

\bibliography{revised_manuscript}

\begin{thebibliography}{}
\expandafter\ifx\csname natexlab\endcsname\relax\def\natexlab#1{#1}\fi

\bibitem[{{Alissandrakis} \& {Gary}(2021)}]{costas2021}
{Alissandrakis}, C.~E., \& {Gary}, D.~E. 2021, \fass, 7, 77

\bibitem[{{Alissandrakis} {$et~al$.}(1980){Alissandrakis}, {Kundu}, \&
  {Lantos}}]{alissandrakis1980}
{Alissandrakis}, C.~E., {Kundu}, M.~R., \& {Lantos}, P. 1980, \aap, 82, 30

\bibitem[{{Aminalragia-Giamini} {$et~al$.}(2021){Aminalragia-Giamini},
  {Raptis}, {Anastasiadis}, {Tsigkanos}, {Sandberg}, {Papaioannou},
  {Papadimitriou}, {Jiggens}, {Aran}, \& {Daglis}}]{giamini2021}
{Aminalragia-Giamini}, S., {Raptis}, S., {Anastasiadis}, A., {$et~al$.} 2021,
  \jswsc, 11, 59

\bibitem[{{Aschwanden}(2019)}]{Aschwanden2019}
{Aschwanden}, M.~J. 2019, Astrophysics and Space Science Library, Vol. 458,
  {New Millennium Solar Physics} (Springer Nature Switzerland AG)

\bibitem[{{Bastian} {$et~al$.}(2025){Bastian}, {Chen}, {Mondal}, \&
  {Saint-Hilaire}}]{bastian2025}
{Bastian}, T., {Chen}, B., {Mondal}, S., \& {Saint-Hilaire}, P. 2025, \solphys,
  300, 90

\bibitem[{Bastian {$et~al$.}(1998)Bastian, Benz, \& Gary}]{bastian1998}
Bastian, T.~S., Benz, A.~O., \& Gary, D.~E. 1998, \araa, 36, 131

\bibitem[{{Bobra} {$et~al$.}(2014){Bobra}, {Sun}, {Hoeksema}, {Turmon}, {Liu},
  {Hayashi}, {Barnes}, \& {Leka}}]{bobra2014}
{Bobra}, M.~G., {Sun}, X., {Hoeksema}, J.~T., {$et~al$.} 2014, \solphys, 289,
  3549

\bibitem[{{Bobra} {$et~al$.}(2021){Bobra}, {Wright}, {Sun}, \&
  {Turmon}}]{bobra2021}
{Bobra}, M.~G., {Wright}, P.~J., {Sun}, X., \& {Turmon}, M.~J. 2021, \apjs,
  256, 26

\bibitem[{Brosius \& White(2006)}]{jeff2006}
Brosius, J.~W., \& White, S.~M. 2006, \apj, 641, L69

\bibitem[{{Camporeale}(2019)}]{camporeale2019}
{Camporeale}, E. 2019, Space Weather, 17, 1166

\bibitem[{{Cane} \& {Richardson}(2003)}]{cane2003}
{Cane}, H.~V., \& {Richardson}, I.~G. 2003, \jgrspace, 108, 1156

\bibitem[{{Carrington}(1859)}]{carrington1859}
{Carrington}, R.~C. 1859, \mnras, 20, 13

\bibitem[{{Cliver} \& {Dietrich}(2013)}]{cliver2013}
{Cliver}, E.~W., \& {Dietrich}, W.~F. 2013, \jswsc, 3, A31

\bibitem[{Coster(2026)}]{coster2026}
Coster, A.~J. 2026, in Proceedings of the United Nations/Germany Workshop on
  the International Space Weather Initiative, ed. N.~Gopalswamy,
  D.~Bany{\'{s}}, \& S.~Gadimova (Singapore: Springer Nature Singapore),
  131--141

\bibitem[{de~Toma {$et~al$.}(2013)de~Toma, Chapman, Preminger, \&
  Cookson}]{deToma2013}
de~Toma, G., Chapman, G.~A., Preminger, D.~G., \& Cookson, A.~M. 2013, \apj,
  770, 89

\bibitem[{{Degenstein} {$et~al$.}(2005){Degenstein}, {Lloyd}, {Bourassa},
  {Gattinger}, \& {Llewellyn}}]{degenstein2005}
{Degenstein}, D.~A., {Lloyd}, N.~D., {Bourassa}, A.~E., {Gattinger}, R.~L., \&
  {Llewellyn}, E.~J. 2005, \grl, 32, L03S11

\bibitem[{{Deshmukh} {$et~al$.}(2023){Deshmukh}, {Baskar}, {Berger}, {Bradley},
  \& {Meiss}}]{deshmukh2023}
{Deshmukh}, V., {Baskar}, S., {Berger}, T.~E., {Bradley}, E., \& {Meiss}, J.~D.
  2023, \aap, 674, A159

\bibitem[{Dikpati {$et~al$.}(2025)Dikpati, Korsós, Norton, Raphaldini, Jain,
  McIntosh, Gilman, Teruya, \& Raouafi}]{dikpati2025}
Dikpati, M., Korsós, M.~B., Norton, A.~A., {$et~al$.} 2025, \apj, 988, 108

\bibitem[{Dun {$et~al$.}(2007)Dun, Kurokawa, Ishii, Liu, \& Zhang}]{dun2007}
Dun, J., Kurokawa, H., Ishii, T.~T., Liu, Y., \& Zhang, H. 2007, \apj, 657, 577

\bibitem[{Eastwood {$et~al$.}(2017)Eastwood, Nakamura, Turc, Mejnertsen, \&
  Hesse}]{eastwood2017}
Eastwood, J., Nakamura, R., Turc, L., Mejnertsen, L., \& Hesse, M. 2017, \ssr,
  212, 1221

\bibitem[{{Gary} {$et~al$.}(2020){Gary}, {Yu}, {Chen}, \&
  {LaVilla}}]{gary2020b}
{Gary}, D., {Yu}, S., {Chen}, B., \& {LaVilla}, V. 2020, in American
  Astronomical Society Meeting Abstracts, Vol. 235, American Astronomical
  Society Meeting Abstracts, 385.01

\bibitem[{{Gopalswamy} {$et~al$.}(2005){Gopalswamy}, {Yashiro}, {Liu},
  {Michalek}, {Vourlidas}, {Kaiser}, \& {Howard}}]{gopal2005}
{Gopalswamy}, N., {Yashiro}, S., {Liu}, Y., {$et~al$.} 2005, \jgrspace, 110,
  A09S15

\bibitem[{{Hale} {$et~al$.}(1919){Hale}, {Ellerman}, {Nicholson}, \&
  {Joy}}]{hale1919}
{Hale}, G.~E., {Ellerman}, F., {Nicholson}, S.~B., \& {Joy}, A.~H. 1919, \apj,
  49, 153

\bibitem[{{Hayakawa} {$et~al$.}(2025){Hayakawa}, {Ebihara}, {Mishev},
  {Koldobskiy}, {Kusano}, {Bechet}, {Yashiro}, {Iwai}, {Shinbori}, {Mursula},
  {Miyake}, {Shiota}, {Silveira}, {Stuart}, {Oliveira}, {Akiyama}, {Ohnishi},
  {Ledvina}, \& {Miyoshi}}]{hayakawa2025}
{Hayakawa}, H., {Ebihara}, Y., {Mishev}, A., {$et~al$.} 2025, \apj, 979, 49

\bibitem[{{Holman}(1985)}]{holman1985}
{Holman}, G.~D. 1985, \apj, 293, 584

\bibitem[{{Holt} \& {Ramaty}(1969)}]{holt1969}
{Holt}, S.~S., \& {Ramaty}, R. 1969, \solphys, 8, 119

\bibitem[{Hurford {$et~al$.}(2003)Hurford, Schwartz, Krucker, Lin, Smith, \&
  Vilmer}]{hurford2003}
Hurford, G.~J., Schwartz, R.~A., Krucker, S., {$et~al$.} 2003, \apj, 595, L77

\bibitem[{{Huttunen} {$et~al$.}(2002){Huttunen}, {Koskinen}, {Pulkkinen},
  {Pulkkinen}, {Palmroth}, {Reeves}, \& {Singer}}]{huttunenhtt2002}
{Huttunen}, K. E.~J., {Koskinen}, H. E.~J., {Pulkkinen}, T.~I., {$et~al$.}
  2002, \jgrspace, 107, 1440

\bibitem[{{Inoue} {$et~al$.}(2018){Inoue}, {Kusano}, {B{\"u}chner}, \&
  {Sk{\'a}la}}]{inoue2018}
{Inoue}, S., {Kusano}, K., {B{\"u}chner}, J., \& {Sk{\'a}la}, J. 2018,
  \natcomm, 9, 174

\bibitem[{{Jaeggli} \& {Norton}(2016)}]{jaeggli2016}
{Jaeggli}, S.~A., \& {Norton}, A.~A. 2016, \apjl, 820, L11

\bibitem[{{Jarolim} {$et~al$.}(2024){Jarolim}, {Veronig}, {Purkhart}, {Zhang},
  \& {Rempel}}]{jarolin2024}
{Jarolim}, R., {Veronig}, A.~M., {Purkhart}, S., {Zhang}, P., \& {Rempel}, M.
  2024, \apjl, 976, L12

\bibitem[{{Jones} {$et~al$.}(2005){Jones}, {Bentley}, {Hunter}, {Iles},
  {Taylor}, \& {Thomas}}]{jones2005}
{Jones}, J.~B.~L., {Bentley}, R.~D., {Hunter}, R., {$et~al$.} 2005, \asr, 36,
  2258

\bibitem[{{Kakinuma} \& {Swarup}(1962)}]{kakinuma1962}
{Kakinuma}, T., \& {Swarup}, G. 1962, \apj, 136, 975

\bibitem[{{Karpen} {$et~al$.}(2024){Karpen}, {Kumar}, {Wyper}, {DeVore}, \&
  {Antiochos}}]{karpen2024}
{Karpen}, J.~T., {Kumar}, P., {Wyper}, P.~F., {DeVore}, C.~R., \& {Antiochos},
  S.~K. 2024, \apj, 966, 27

\bibitem[{{Kataoka} {$et~al$.}(2021){Kataoka}, {Chaston}, {Knudsen}, {Lynch},
  {Lysak}, {Song}, {Rankin}, {Murase}, {Sakanoi}, {Semeter}, {Watanabe}, \&
  {Whiter}}]{kataoka2021}
{Kataoka}, R., {Chaston}, C., {Knudsen}, D., {$et~al$.} 2021, \ssr, 217, 17

\bibitem[{{Keller} \& {Nso Staff}(1998)}]{keller1998}
{Keller}, C.~U., \& {Nso Staff}. 1998, in Astronomical Society of the Pacific
  Conference Series, Vol. 154, Cool Stars, Stellar Systems, and the Sun, ed.
  R.~A. {Donahue} \& J.~A. {Bookbinder}, 636

\bibitem[{{Klein} {$et~al$.}(2018){Klein}, {Matamoros}, \&
  {Zucca}}]{ludwig2018}
{Klein}, K.-L., {Matamoros}, C.~S., \& {Zucca}, P. 2018, Comptes Rendus
  Physique, 19, 36

\bibitem[{{Kontogiannis}(2024)}]{kontogiannis2024}
{Kontogiannis}, I. 2024, \aap, 690, L10

\bibitem[{{Kosovich} {$et~al$.}(2024){Kosovich}, {Kosovichev}, {Sadykov},
  {Kasapis}, {Kitiashvili}, {O'Keefe}, {Ali}, {Oria}, {Granovsky}, {Chong}, \&
  {Nita}}]{kosovich2024}
{Kosovich}, P.~A., {Kosovichev}, A.~G., {Sadykov}, V.~M., {$et~al$.} 2024,
  \apj, 972, 169

\bibitem[{{Kundu} {$et~al$.}(1977){Kundu}, {Alissandrakis}, {Bregman}, \&
  {Hin}}]{kundu1977}
{Kundu}, M.~R., {Alissandrakis}, C.~E., {Bregman}, J.~D., \& {Hin}, A.~C. 1977,
  \apj, 213, 278

\bibitem[{{K{\"u}nzel}(1965)}]{kunzel1965}
{K{\"u}nzel}, H. 1965, Astron. Nachr., 288, 177

\bibitem[{{Lanzerotti}(2001)}]{lanzerotti2001}
{Lanzerotti}, L.~J. 2001, \geophysmonogr, 125, 11

\bibitem[{{Lee} {$et~al$.}(1998){Lee}, {McClymont}, {Miki{\'c}}, {White}, \&
  {Kundu}}]{lee1998}
{Lee}, J., {McClymont}, A.~N., {Miki{\'c}}, Z., {White}, S.~M., \& {Kundu},
  M.~R. 1998, \apj, 501, 853

\bibitem[{{Lef{\`e}vre} \& {Clette}(2011)}]{lefevre2011}
{Lef{\`e}vre}, L., \& {Clette}, F. 2011, \aap, 536, L11

\bibitem[{{Leske} {$et~al$.}(2003){Leske}, {Wiedenbeck}, {Cohen}, {Mewaldt},
  {Cummings}, {Stone}, \& {von Rosenvinge}}]{leske2003}
{Leske}, R.~A., {Wiedenbeck}, M.~E., {Cohen}, C.~M.~S., {$et~al$.} 2003, in
  International Cosmic Ray Conference, Vol.~6, International Cosmic Ray
  Conference, 3253

\bibitem[{{Lin} {$et~al$.}(2003){Lin}, {Krucker}, {Hurford}, {Smith}, {Hudson},
  {Holman}, {Schwartz}, {Dennis}, {Share}, {Murphy}, {Emslie}, {Johns-Krull},
  \& {Vilmer}}]{lin2003}
{Lin}, R.~P., {Krucker}, S., {Hurford}, G.~J., {$et~al$.} 2003, \apjl, 595, L69

\bibitem[{{Livingston} {$et~al$.}(2006){Livingston}, {Harvey}, {Malanushenko},
  \& {Webster}}]{livingston2006}
{Livingston}, W., {Harvey}, J.~W., {Malanushenko}, O.~V., \& {Webster}, L.
  2006, \solphys, 239, 41

\bibitem[{Lozitsky(2009)}]{lozitsky2009}
Lozitsky, V.~G. 2009, \astl, 35, 136

\bibitem[{{Lugaz} {$et~al$.}(2009){Lugaz}, {Roussev}, \& {Sokolov}}]{lugas2009}
{Lugaz}, N., {Roussev}, I.~I., \& {Sokolov}, I.~V. 2009, in IAU Symposium, Vol.
  257, Universal Heliophysical Processes, ed. N.~{Gopalswamy} \& D.~F. {Webb},
  391--398

\bibitem[{{Mackay} \& {van Ballegooijen}(2006)}]{mackay2006}
{Mackay}, D.~H., \& {van Ballegooijen}, A.~A. 2006, \apj, 641, 577

\bibitem[{{Manoharan} \& {Kundu}(2003)}]{mano2003}
{Manoharan}, P.~K., \& {Kundu}, M.~R. 2003, \apj, 592, 597

\bibitem[{Manoharan {$et~al$.}(2023)Manoharan, Salter, White, Perillat,
  Fernandez, Perera, Venkataraman, \& Brum}]{mano2023solar}
Manoharan, P.~K., Salter, C.~J., White, S.~M., {$et~al$.} 2023, \solphys, 298,
  124

\bibitem[{{Manoharan} {$et~al$.}(2001){Manoharan}, {Tokumaru}, {Pick},
  {Subramanian}, {Ipavich}, {Schenk}, {Kaiser}, {Lepping}, \&
  {Vourlidas}}]{mano2001ApJ}
{Manoharan}, P.~K., {Tokumaru}, M., {Pick}, M., {$et~al$.} 2001, \apj, 559,
  1180

\bibitem[{Mason \& Hoeksema(2010)}]{mason2010}
Mason, J.~P., \& Hoeksema, J.~T. 2010, \apj, 723, 634

\bibitem[{{Melrose}(1980)}]{melrose1980}
{Melrose}, D.~B. 1980, \ssr, 26, 3

\bibitem[{{Metcalf} {$et~al$.}(1994){Metcalf}, {Canfield}, {Hudson}, {Mickey},
  {Wulser}, {Martens}, \& {Tsuneta}}]{metcalf1994}
{Metcalf}, T.~R., {Canfield}, R.~C., {Hudson}, H.~S., {$et~al$.} 1994, \apj,
  428, 860

\bibitem[{{Metcalf} {$et~al$.}(2005){Metcalf}, {Leka}, \&
  {Mickey}}]{metcalf2005}
{Metcalf}, T.~R., {Leka}, K.~D., \& {Mickey}, D.~L. 2005, \apjl, 623, L53

\bibitem[{{Moon} {$et~al$.}(2005){Moon}, {Cho}, {Dryer}, {Kim}, {Bong}, {Chae},
  \& {Park}}]{moon2005}
{Moon}, Y.-J., {Cho}, K.-S., {Dryer}, M., {$et~al$.} 2005, \apj, 624, 414

\bibitem[{Newman {$et~al$.}(2025)Newman, Hall, Farris, Singh, Pogorelov,
  Benson, Raza, \& Trital}]{newman2025}
Newman, T.~S., Hall, C.~W., Farris, L., {$et~al$.} 2025, \apjs, 280, 54

\bibitem[{{N{\'u}{\~n}ez}(2011)}]{nunez2011}
{N{\'u}{\~n}ez}, M. 2011, Space Weather, 9, S07003

\bibitem[{{Pick} \& {Vilmer}(2003)}]{pick2003}
{Pick}, M., \& {Vilmer}, N. 2003, in Astrophysics and Space Science Library,
  Vol. 285, {Information Handling in Astronomy --- Historical Vistas}, ed.
  A.~{Heck} (Kluwer Academic Publishers), 109--125

\bibitem[{Pick \& Vilmer(2008)}]{pick2008}
Pick, M., \& Vilmer, N. 2008, \aapr, 16, 1

\bibitem[{{Priest}(2023)}]{priest2023}
{Priest}, E. 2023, \asr, 71, 1856

\bibitem[{{Priest} \& {Forbes}(2002)}]{priest2002}
{Priest}, E.~R., \& {Forbes}, T.~G. 2002, \aapr, 10, 313

\bibitem[{Raymond {$et~al$.}(2003)Raymond, Ciaravella, Dobrzycka, Strachan, Ko,
  Uzzo, \& Raouafi}]{raymond2003}
Raymond, J.~C., Ciaravella, A., Dobrzycka, D., {$et~al$.} 2003, \apj, 597, 1106

\bibitem[{Roeder \& Jordanova(2020)}]{vania2020}
Roeder, J.~L., \& Jordanova, V.~K. 2020, in {Ring Current Investigations}, ed.
  V.~K. {Jordanova}, R.~{Ilie}, \& M.~W. {Chen} (Elsevier), 245--269

\bibitem[{{Romano} {$et~al$.}(2024){Romano}, {Elmhamdi}, {Marassi},
  {Contarino}, \& {L.}}]{romano2024}
{Romano}, P., {Elmhamdi}, A., {Marassi}, A., {Contarino}, \& {L.} 2024, \apjl,
  973, L31

\bibitem[{{Scherrer} {$et~al$.}(1995){Scherrer}, {Bogart}, {Bush}, {Hoeksema},
  {Kosovichev}, {Schou}, {Rosenberg}, {Springer}, {Tarbell}, {Title},
  {Wolfson}, {Zayer}, \& {MDI Engineering Team}}]{scherrer1995}
{Scherrer}, P.~H., {Bogart}, R.~S., {Bush}, R.~I., {$et~al$.} 1995, \solphys,
  162, 129

\bibitem[{{Scherrer} {$et~al$.}(2012){Scherrer}, {Schou}, {Bush}, {Kosovichev},
  {Bogart}, {Hoeksema}, {Liu}, {Duvall}, {Zhao}, {Title}, {Schrijver},
  {Tarbell}, \& {Tomczyk}}]{scherrer2012}
{Scherrer}, P.~H., {Schou}, J., {Bush}, R.~I., {$et~al$.} 2012, \solphys, 275,
  207

\bibitem[{{Schmieder} {$et~al$.}(2020){Schmieder}, {Kim}, {Grison},
  {Bocchialini}, {Kwon}, {Poedts}, \& {D{\'e}moulin}}]{brigitte2020}
{Schmieder}, B., {Kim}, R.-S., {Grison}, B., {$et~al$.} 2020, \jgrspace, 125,
  e27529

\bibitem[{{Svalgaard} \& {Sun}(2016)}]{svalgaard2016}
{Svalgaard}, L., \& {Sun}, X. 2016, in SDO 2016: Unraveling the Sun's
  Complexity, ed. W.~D. {Pesnell} \& B.~{Thompson}, 28

\bibitem[{Townsend {$et~al$.}(2003)Townsend, Zapp, Stephens, \&
  Hoff}]{townsend2003}
Townsend, L., Zapp, E., Stephens, D., \& Hoff, J. 2003, \tns, 50, 2307

\bibitem[{{Tsurutani} {$et~al$.}(2003){Tsurutani}, {Gonzalez}, {Lakhina}, \&
  {Alex}}]{tsurutani2003}
{Tsurutani}, B.~T., {Gonzalez}, W.~D., {Lakhina}, G.~S., \& {Alex}, S. 2003,
  \jgrspace, 108, 1268

\bibitem[{Wang {$et~al$.}(2002)Wang, Gallagher, Yurchyshyn, Yang, \&
  Goode}]{wang2002}
Wang, H., Gallagher, P., Yurchyshyn, V., Yang, G., \& Goode, P.~R. 2002, \apj,
  569, 1026

\bibitem[{{Watanabe} {$et~al$.}(2003){Watanabe}, {Muraki}, {Matsubara},
  {Murakami}, {Sako}, {Tsuchiya}, {Masuda}, {Yoshimori}, {Ohmori}, {Miranda},
  {Martinic}, {Ticona}, {Velarde}, {Kakimoto}, {Ogio}, {Tsunesada}, {Tokuno},
  \& {Shirasaki}}]{watanabe2003}
{Watanabe}, K., {Muraki}, Y., {Matsubara}, Y., {$et~al$.} 2003, \apj, 592, 590

\bibitem[{{White}(2004)}]{white2004}
{White}, S.~M. 2004, in Astrophysics and Space Science Library, Vol. 314,
  Astrophysics and Space Science Library, ed. D.~E. {Gary} \& C.~U. {Keller},
  89

\bibitem[{White(2007)}]{white2007b}
White, S.~M. 2007, \ajp, 16, 189

\bibitem[{{Whitman} {$et~al$.}(2023){Whitman}, {Egeland}, {Richardson},
  {Allison}, {Quinn}, {Barzilla}, {Kitiashvili}, {Sadykov}, {Bain},
  {Dierckxsens}, {Mays}, {Tadesse}, {Lee}, {Semones}, {Luhmann},
  {N{\'u}{\~n}ez}, {White}, {Kahler}, {Ling}, {Smart}, \& et~al.}]{WHITMAN2023}
{Whitman}, K., {Egeland}, R., {Richardson}, I.~G., {$et~al$.} 2023, \asr, 72,
  5161

\bibitem[{{Wiegelmann} {$et~al$.}(2017){Wiegelmann}, {Petrie}, \&
  {Riley}}]{wiegelmann2017}
{Wiegelmann}, T., {Petrie}, G. J.~D., \& {Riley}, P. 2017, \ssr, 210, 249

\bibitem[{{Wiehl} {$et~al$.}(1985){Wiehl}, {Batchelor}, {Crannell}, {Dennis},
  {Price}, \& {Magun}}]{wiehl1985}
{Wiehl}, H.~J., {Batchelor}, D.~A., {Crannell}, C.~J., {$et~al$.} 1985,
  \solphys, 96, 339

\bibitem[{Wu {$et~al$.}(2006)Wu, Wang, Liu, \& Hoeksema}]{STWU2006}
Wu, S., Wang, A., Liu, Y., \& Hoeksema, J.~T. 2006, \apj, 652, 800

\bibitem[{{Zheleznyakov}(1962)}]{zheleznyakov1962}
{Zheleznyakov}, V.~V. 1962, \sovast, 6, 3

\bibitem[{{Zlotnik}(1968)}]{zlotnik1968}
{Zlotnik}, E.~Y. 1968, \sovast, 12, 245

\end{thebibliography}

\end{document}